\documentclass{jfm}
\pdfoutput=1

\usepackage{graphicx}
\graphicspath{{./figures/}}
\usepackage{amsmath}
\usepackage{mathtools}
\usepackage{newtxtext}

\usepackage{newtxmath}
\usepackage{bm}
\usepackage{natbib}

\newtheorem{theorem}{Theorem}[section]
\newtheorem{lemma}[theorem]{Lemma}
\numberwithin{equation}{section}

\newcommand{\rmi}{\mathrm{i}}
\newcommand{\rme}{\mathrm{e}}
\newcommand{\rmd}{\mathrm{d}}
\newcommand{\sgn}{\operatorname{sgn}}
\newcommand{\tr}{\operatorname{tr}}

\shorttitle{Viscous critical-layer eigenmodes in swirling vortices}
\shortauthor{S. Lee}

\title{Existence and degenerate-perturbation bifurcation of viscous critical-layer eigenmodes in swirling vortices}

\author{Sangjoon Lee\aff{1}\corresp{\email{sangjoon.lee@ntu.edu.sg}}}

\affiliation{\aff{1}School of Mechanical and Aerospace Engineering, Nanyang Technological University, 50 Nanyang Avenue, Singapore 639798}

\begin{document}

\maketitle

\begin{abstract}
Linear disturbances of an unbounded swirling $q$-vortex at high Reynolds numbers ($\Rey \gg 1$) are analysed to resolve the mathematical distinction between the area-filling potential spectrum ($\sigma_p^\nu$) and the two curved branches of the viscous critical-layer spectrum ($\sigma_c^\nu$) reported by Lee \& Marcus (\textit{J.~Fluid Mech.}, vol.~967, 2023, A2). Matching axis-regular centreline solutions to finite-energy far-field solutions defines an analytic Wronskian determinant outside the free-stream continuous spectrum that cannot vanish at large growth rates due to viscous dissipation. Its zeros are therefore isolated points, excluding two-dimensional areas of exact eigenvalues. Semiclassical estimates confirm that $\sigma_p^\nu$ consists solely of transient $O(\Rey^{-1/4})$ wavepacket pseudomodes with positive residuals. Conversely, at each resonant radius $r_c$ where a helical wave co-moves with the base flow, inviscid disturbances decouple into two degenerate inner-core and exterior Frobenius modes. Viscous diffusion across an $O(\Rey^{-1/3})$ critical layer couples these outer profiles and establishes $\sigma_c^\nu$ as matched asymptotic eigensolutions. Whereas non-Hermitian biorthogonal perturbation theory yields regular $O(\Rey^{-1})$ damping for smooth discrete Kelvin waves, inner-layer regularisation of the critical-layer doublet produces a $2 \times 2$ secular determinant analogous to degenerate perturbation theory in quantum mechanics. Lack of radial symmetry across $r_c$ splits the single inviscid continuum into two damped curves separated by $O(|\Phi_c'|^{2/3}\Rey^{-1/3})$, in quantitative agreement with mapped Legendre spectral computations from $\Rey = 10^3$ to $10^6$.
\end{abstract}

\par\vbox{\centerline{\rule[4pt]{30pc}{0.4pt}}}\vskip 12pt

\section{Introduction}\label{sec:intro}

Trailing vortices behind heavy commercial aircraft persist over many kilometres, motivating sustained experimental and theoretical study of wake-vortex decay \citep{leweke2016dynamics, hallock2018review}. When an isolated trailing vortex is modelled as the swirling $q$-vortex \citep{batchelor1964axial, lessen1974stability}, realistic flight conditions correspond to strong swirl ($q \gtrsim 1.5$). In this regime, inviscid cores are linearly neutrally stable unless accompanied by intense axial shear \citep{leibovich1983sufficient, heaton2007centre}, and finite viscosity predominantly damps discrete core waves \citep{khorrami1991viscous, fabre2004viscous}. Vortex breakup and disturbance growth therefore depend on continuous-spectrum critical-layer dynamics, which control damping thresholds in strained vortex pairs \citep{leweke2016dynamics, ayapilla2026triangular}, triadic wave resonances \citep{wang2026triadic} and non-modal transient amplification \citep{heaton2007transient, mao2012transient}. In particular, \citet{lee2025transient} showed that viscous critical-layer modes dominate optimal transient growth over other continuous families and can be triggered selectively by drag from peripheral inertial particles.

In an ideal inviscid vortex ($\nu \equiv \Rey^{-1} = 0$), linear disturbances separate into smooth discrete Kelvin waves and singular continuous-spectrum modes ($\sigma_c^0$). Each continuous mode possesses a critical layer at a resonant cylindrical shell $r = r_c$ where the helical wave co-moves with the swirling fluid, tilting radial displacements into sharp velocity gradients \citep{howard1962hydrodynamic, drazin2004hydrodynamic} and placing $\sigma_c^0$ on the imaginary axis for monotonic zero-axial-flow cores \citep{gallay2020spectral}. Restoring small viscosity ($\nu \to 0^+$) smears this jump into a thin diffusive layer while raising the radial differential order as $r \to \infty$ \citep[see][p.~268]{fabre2006kelvin}. Although classical parallel shear-flow theory matches outer profiles across an $O(\Rey^{-1/3})$ diffusive layer \citep{lin1955hydrodynamic, koppel1964stability}, prior vortex asymptotics deformed the radial contour into the complex plane to study isolated Landau-damped quasi-modes \citep{sipp2003widnall, ledizes2004viscous, fabre2006kelvin}, leaving the real-radius continuum $\sigma_c^0$ ($r_c > 0$) unresolved. When the viscous Batchelor vortex was instead discretised on a truncated radial domain, \citet{mao2011continuous} obtained a two-dimensional damped region termed the `potential' family ($\sigma_p^\nu$), bounded by semiclassical WKBJ wavepacket conditions \citep{davies1999semiclassical, trefethen2005wavepacket, obrist2010wavepacket}. Observing this non-normal spectral region across vortex models, \citet[p.~17]{bolle2021linear} suggested that it might represent the viscous remnants of $\sigma_c^0$.

That interpretation was challenged by \citet{lee2023linear} using a toroidal--poloidal spectral collocation method built on algebraically mapped associated Legendre functions \citep{matsushima1995polar, matsushima1997unbounded}. By enforcing centreline smoothness at $r = 0$ and solenoidal decay as $r \to \infty$ without outer-wall truncation \citep{mayer1992viscous, mao2011continuous, bolle2021linear}, \citet{lee2023linear} uncovered two continuous curved branches near the least-damped edge of $\sigma_p^\nu$, designated the viscous critical-layer spectrum ($\sigma_c^\nu$). Modes on $\sigma_c^\nu$ concentrate shear oscillations within an $O(\Rey^{-1/3})$ shell around $r_c$ while retaining outer velocity tails matching inviscid critical-layer disturbances, whereas modes inside $\sigma_p^\nu$ are localised wavepackets lacking outer inviscid structure. Noting that inviscid critical-layer eigenvalues appear in close pairs from two Frobenius solutions across $r_c$ \citep{roy2014linearized, gallay2020spectral}, \citet{lee2023linear} conjectured that viscosity lifts a two-fold singular degeneracy as in quantum mechanics \citep[e.g.][pp.~300--305]{sakurai2021modern}. However, finite matrix discretisations yield discrete points whose behaviour on non-normal continuous loci is suggestive rather than definitive \citep{trefethen2005spectra, lee2023linear}, and \citet{lee2025transient} subsequently treated $\sigma_c^\nu$ and $\sigma_p^\nu$ as numerical inputs. To the best of our knowledge, an analytical proof showing why $\sigma_c^\nu$ forms true asymptotic eigensolutions while $\sigma_p^\nu$ consists solely of approximate pseudomodes, and predicting this two-branch splitting from perturbation theory, remains lacking.

This gap motivates our central question: why does small viscosity split the inviscid critical-layer continuum $\sigma_c^0$ into the two curves of $\sigma_c^\nu$, while filling the adjacent area $\sigma_p^\nu$ with non-convergent wavepackets? In this paper, we answer this question for three-dimensional linear perturbations of a swirling $q$-vortex with azimuthal and axial wavenumbers $m$ and $\kappa$, respectively, at high Reynolds numbers ($\Rey \gg 1$). One could frame the problem in abstract operator spaces, but we instead retain only the physical integral balances and matched inner-layer equations needed to reach direct physical conclusions, referring to established literature for routine derivations. First, by combining sixth-order boundary counting with kinetic-energy dissipation outside the free-stream continuous spectrum, we prove that exact finite-energy eigenvalues are isolated points, while semiclassical bounds confirm that $\sigma_p^\nu$ consists strictly of approximate $O(\Rey^{-1/4})$ wavepacket pseudomodes. Conversely, matching the two-fold inner-core and exterior Frobenius solutions across the $O(\Rey^{-1/3})$ diffusive critical layer establishes $\sigma_c^\nu$ as matched asymptotic eigensolutions. Second, applying non-Hermitian biorthogonal perturbation theory \citep{kato1995perturbation, schmid2001stability} to $\mathcal{L}_{m\kappa}^\nu = \mathcal{L}_{m\kappa}^0 + \Rey^{-1}\nabla_{m\kappa}^2$ contrasts regular $O(\Rey^{-1})$ Kelvin-wave damping against a regularised $2 \times 2$ secular determinant analogous to degenerate Rayleigh--Schr\"odinger theory \citep{landau1977quantum, sakurai2021modern} that predicts the $O(|\Phi_c'|^{2/3}\Rey^{-1/3})$ two-branch splitting. Both predictions are tested against open-source \texttt{MLegS} computations \citep{lee2023linear, lee2026mlegs} across $\Rey = 10^3$ to $10^6$ for Lamb--Oseen and strong-swirling ($q \gtrsim 1.5$) Batchelor vortices. It should be noted that our scope is restricted to finite-energy disturbances decaying as $r \to \infty$, and thus non-decaying free-stream waves are excluded beyond identifying their spectral boundary.

The remainder of the paper is structured as follows. In \S\,2, the swirling $q$-vortex equations, boundary conditions and spectral definitions are formulated. In \S\,3, two-dimensional exact point spectra are excluded and the wavepacket-pseudomode nature of $\sigma_p^\nu$ is established (Theorem~\ref{thm:no_2d_spectrum}). In \S\,4, the two-fold inviscid critical-layer degeneracy (Lemma~\ref{lem:frobenius}) is matched across the $O(\Rey^{-1/3})$ diffusive layer to obtain the two viscous branches $\sigma_{c,\pm}^\nu$ (Theorem~\ref{thm:koppel_matching}). In \S\,5, regular $O(\Rey^{-1})$ Kelvin damping (Lemma~\ref{lem:nondeg_kelvin}) is contrasted against the regularised $2 \times 2$ degenerate secular bifurcation (Theorem~\ref{thm:secular_2x2}). Numerical \texttt{MLegS} benchmarks follow in \S\,6, conclusions are summarised in \S\,7 and supplementary critical-layer and multi-Reynolds-number data are tabulated in Appendix~\ref{app:supp_data}.

\section{Physical model and governing equations}\label{sec:formulation}

\subsection{Base swirling vortex and linearised perturbation equations}\label{sec:gov_eq}

We consider an incompressible Newtonian fluid of constant density $\rho$ and kinematic viscosity $\nu$ surrounding an isolated, axisymmetric columnar vortex in an unbounded domain $\mathbb{R}^3$, expressed in cylindrical coordinates $(r, \phi, z)$ with unit vectors $(\hat{\boldsymbol{e}}_r, \hat{\boldsymbol{e}}_\phi, \hat{\boldsymbol{e}}_z)$. All variables are non-dimensionalised with respect to the characteristic core radius $R_0$ as the length scale, $U_0 \equiv \Gamma/(2\pi R_0)$ as the velocity scale (where $\Gamma$ denotes the far-field circulation), $R_0/U_0$ as the convective timescale and $\rho U_0^2$ as the dynamic pressure scale \citep[p.~755]{lessen1974stability}. The resulting Reynolds number, denoted $\Rey$, is defined as $\Rey \equiv U_0 R_0 / \nu \in (0, \infty)$ \citep{lee2023linear}, which typically spans $10^4$ to $10^7$ between laboratory towing-tank or wind-tunnel vortices and full-scale flight trailing vortices \citep{leweke2016dynamics, hallock2018review}.

The undisturbed base flow is given by the $q$-vortex profile \citep{batchelor1964axial, lessen1974stability},
\begin{equation}\label{eq:base_vel}
\bar{\boldsymbol{U}}(r) = \bar{U}_\phi(r)\hat{\boldsymbol{e}}_\phi + \bar{U}_z(r)\hat{\boldsymbol{e}}_z = \left(\frac{1 - \rme^{-r^2}}{r}\right)\hat{\boldsymbol{e}}_\phi + \left(\frac{1}{q}\rme^{-r^2}\right)\hat{\boldsymbol{e}}_z, \qquad r \in (0, \infty),
\end{equation}
where $q \in \mathbb{R} \setminus \{0\}$ is the swirl number, and the zero-axial-flow limit $1/q \to 0$ (written $q = \infty$) reduces to the pure-swirl Lamb--Oseen vortex (whose azimuthal velocity peaks at $r \approx 1.122$). Following standard high-$\Rey$ quasi-steady stability theory \citep{lessen1974stability, ledizes2004viscous, fabre2006kelvin, mao2011continuous, lee2023linear}, slow viscous spreading of the base core over $O(\Rey)$ diffusive times is neglected over the much shorter convective timescales of linear disturbances. From (\ref{eq:base_vel}), the local angular velocity $\Omega(r) \equiv \bar{U}_\phi(r)/r$ and base vorticity $\bar{\boldsymbol{\omega}}(r) \equiv \bnabla \times \bar{\boldsymbol{U}}(r)$ take the forms
\begin{equation}\label{eq:base_vort}
\Omega(r) = \frac{1 - \rme^{-r^2}}{r^2}, \qquad \bar{\boldsymbol{\omega}}(r) = -\frac{\rmd\bar{U}_z}{\rmd r}\hat{\boldsymbol{e}}_\phi + \bar{\omega}_z(r)\hat{\boldsymbol{e}}_z = \left(\frac{2r}{q}\rme^{-r^2}\right)\hat{\boldsymbol{e}}_\phi + \left(2\rme^{-r^2}\right)\hat{\boldsymbol{e}}_z,
\end{equation}
where the axial vorticity $\bar{\omega}_z(r) = 2\Omega(r) + r\,\rmd\Omega/\rmd r = 2\rme^{-r^2}$ is Gaussian in the core ($\Omega(0) = 1$, $\bar{\omega}_z(0) = 2$), the angular velocity decreases monotonically outward ($\rmd\Omega/\rmd r < 0$ for all $r > 0$) and $\Omega(r) \sim r^{-2}$ in the nearly irrotational far field where $\bar{\omega}_z$ and $\bar{U}_z$ decay as $O(\rme^{-r^2})$.

Superimposing infinitesimal helical normal-mode disturbances of integer azimuthal wavenumber $m \in \mathbb{Z}$, axial wavenumber $\kappa \in \mathbb{R} \setminus \{0\}$ and complex temporal growth (or decay) rate $\sigma = \sigma_r + \rmi\sigma_i \in \mathbb{C}$,
\begin{equation}\label{eq:normal_mode}
\boldsymbol{u}'(r, \phi, z, t) = \tilde{\boldsymbol{u}}(r)\,\rme^{\rmi(m\phi + \kappa z) + \sigma t}, \qquad p'(r, \phi, z, t) = \tilde{p}(r)\,\rme^{\rmi(m\phi + \kappa z) + \sigma t},
\end{equation}
where $\sigma_r = \Real(\sigma)$ is the temporal growth or damping rate and $-\sigma_i = -\Imag(\sigma)$ is the oscillation frequency, linearisation of the incompressible Navier--Stokes equations around $\bar{\boldsymbol{U}}(r)$ yields in rotational form \citep{lee2023linear}
\begin{equation}\label{eq:lamb_form}
\bnabla_{m\kappa} \bcdot \tilde{\boldsymbol{u}} = 0, \qquad \sigma\tilde{\boldsymbol{u}} = -\bnabla_{m\kappa}\tilde{\varphi} + \bar{\boldsymbol{U}} \times \tilde{\boldsymbol{\omega}} - \bar{\boldsymbol{\omega}} \times \tilde{\boldsymbol{u}} + \frac{1}{\Rey}\nabla_{m\kappa}^2\tilde{\boldsymbol{u}},
\end{equation}
where $\tilde{\boldsymbol{\omega}} \equiv \bnabla_{m\kappa} \times \tilde{\boldsymbol{u}}$ denotes the perturbation vorticity, $\tilde{\varphi} \equiv \bar{\boldsymbol{U}} \bcdot \tilde{\boldsymbol{u}} + \tilde{p}$ is the linearised specific energy head and the subscript $m\kappa$ replaces $\partial/\partial\phi$ and $\partial/\partial z$ with $\rmi m$ and $\rmi\kappa$, respectively. Expanding (\ref{eq:lamb_form}) in cylindrical velocity components $\tilde{\boldsymbol{u}} = (\tilde{u}_r, \tilde{u}_\phi, \tilde{u}_z)^{\mathsf{T}}$ gives
\begin{subequations}\label{eq:prim_sys}
\begin{align}
\left(\sigma + \rmi\omega_c(r)\right)\tilde{u}_r - 2\Omega(r)\tilde{u}_\phi + \frac{\rmd\tilde{p}}{\rmd r} &= \frac{1}{\Rey}\left(\nabla_{m\kappa}^2\tilde{u}_r - \frac{\tilde{u}_r}{r^2} - \frac{2\rmi m}{r^2}\tilde{u}_\phi\right), \label{eq:prim_r} \\
\left(\sigma + \rmi\omega_c(r)\right)\tilde{u}_\phi + \bar{\omega}_z(r)\tilde{u}_r + \frac{\rmi m}{r}\tilde{p} &= \frac{1}{\Rey}\left(\nabla_{m\kappa}^2\tilde{u}_\phi - \frac{\tilde{u}_\phi}{r^2} + \frac{2\rmi m}{r^2}\tilde{u}_r\right), \label{eq:prim_phi} \\
\left(\sigma + \rmi\omega_c(r)\right)\tilde{u}_z + \frac{\rmd\bar{U}_z}{\rmd r}\tilde{u}_r + \rmi\kappa\tilde{p} &= \frac{1}{\Rey}\nabla_{m\kappa}^2\tilde{u}_z, \label{eq:prim_z} \\
\frac{1}{r}\frac{\rmd(r\tilde{u}_r)}{\rmd r} + \frac{\rmi m}{r}\tilde{u}_\phi + \rmi\kappa\tilde{u}_z &= 0, \label{eq:prim_cont}
\end{align}
\end{subequations}
where the transverse and three-dimensional scalar Laplacians, the local base-flow advection frequency $\omega_c(r)$ and the Doppler-shifted frequency $\gamma(r;\sigma)$ are defined as
\begin{subequations}\label{eq:op_defs}
\begin{align}
\Delta_{\perp,m} &\equiv \frac{1}{r}\frac{\rmd}{\rmd r}\left(r\frac{\rmd}{\rmd r}\right) - \frac{m^2}{r^2}, & \nabla_{m\kappa}^2 &\equiv \Delta_{\perp,m} - \kappa^2, \label{eq:lap_defs} \\
\omega_c(r) &\equiv m\Omega(r) + \kappa\bar{U}_z(r), & \gamma(r;\sigma) &\equiv -\rmi\sigma + \omega_c(r) = -\rmi\left(\sigma + \rmi\omega_c(r)\right). \label{eq:doppler_defs}
\end{align}
\end{subequations}
Physically, $\omega_c(r)$ is the angular-and-axial advection rate at which the swirling base flow advects a helical wave crest of pitch $(m, \kappa)$ past radius $r$, while $\gamma(r;\sigma)$ is the intrinsic frequency experienced by a fluid parcel moving with the mean flow at that radius.

\subsection{Boundary regularity, poloidal--toroidal form and spectral definitions}\label{sec:func_space}

For a disturbance of an isolated vortex in an open fluid to be physically realisable, it must possess finite kinetic energy per unit axial wavelength and remain smooth across the vortex axis $r = 0$. Finite disturbance energy requires $\tilde{\boldsymbol{u}}$ to belong to the solenoidal space $\mathcal{H}_{m\kappa}$ equipped with the kinetic-energy inner product and norm \citep{mao2012transient, lee2025transient}
\begin{equation}\label{eq:energy_ip}
\langle \tilde{\boldsymbol{v}}, \tilde{\boldsymbol{u}} \rangle_E \equiv \int_0^\infty \left(\tilde{v}_r^*\tilde{u}_r + \tilde{v}_\phi^*\tilde{u}_\phi + \tilde{v}_z^*\tilde{u}_z\right) r\,\rmd r, \qquad E(\tilde{\boldsymbol{u}}) \equiv \|\tilde{\boldsymbol{u}}\|_E^2 = \langle \tilde{\boldsymbol{u}}, \tilde{\boldsymbol{u}} \rangle_E < \infty,
\end{equation}
where asterisks denote complex conjugation. Because $r = 0$ is only a coordinate axis rather than a physical boundary, Cartesian smoothness across $(x, y) = (0, 0)$ requires scalar fields of azimuthal order $m$ to expand near the axis as $r^{|m|}\sum_{s=0}^\infty c_s r^{2s}$. This series requirement is equivalent to the cylindrical pole conditions on $(\tilde{u}_r, \tilde{u}_\phi, \tilde{u}_z, \tilde{p})$ established by \citet[pp.~339--342]{ash1995vortex} and \citet{matsushima1995polar}.

To eliminate pressure and satisfy continuity (\ref{eq:prim_cont}) automatically without raising spatial derivative order, we adopt the cylindrical toroidal--poloidal decomposition $\tilde{\boldsymbol{u}} = \bnabla_{m\kappa} \times (\tilde{\psi}\hat{\boldsymbol{e}}_z) + \bnabla_{m\kappa} \times [\bnabla_{m\kappa} \times (\tilde{\chi}\hat{\boldsymbol{e}}_z)]$ in terms of the toroidal and poloidal streamfunctions $\tilde{\boldsymbol{\wp}}(r) \equiv (\tilde{\psi}(r), \tilde{\chi}(r))^{\mathsf{T}}$ \citep{matsushima1997unbounded, lee2023linear, lee2025transient}, giving
\begin{equation}\label{eq:tp_recon}
\tilde{u}_r = \frac{\rmi m}{r}\tilde{\psi} + \rmi\kappa\frac{\rmd\tilde{\chi}}{\rmd r}, \qquad \tilde{u}_\phi = -\frac{\rmd\tilde{\psi}}{\rmd r} - \frac{\kappa m}{r}\tilde{\chi}, \qquad \tilde{u}_z = -\Delta_{\perp,m}\tilde{\chi},
\end{equation}
together with axial vorticity $\tilde{\omega}_z = -\Delta_{\perp,m}\tilde{\psi}$. It is clarified here that (\ref{eq:tp_recon}) corrects a minor typographical slip in equation~(B5) of \citet{lee2023linear}, where $\tilde{\psi}$ appeared in place of $\tilde{\chi}$ in $\tilde{u}_z$, whereas their equation~(2.13) states $\tilde{u}_z = -\Delta_{\perp,m}\tilde{\chi}$. As proven by \citet{matsushima1997unbounded} and \citet[\S\,2.3 and Appendix~B]{lee2023linear}, inverting $-\Delta_{\perp,m}\tilde{\psi} = \tilde{\omega}_z$ and $-\Delta_{\perp,m}\tilde{\chi} = \tilde{u}_z$ under $\tilde{\psi}, \tilde{\chi} \to 0$ as $r \to \infty$ defines an invertible one-to-one projection $\mathbb{P}_{m\kappa} : \tilde{\boldsymbol{u}} \mapsto \tilde{\boldsymbol{\wp}}$ on smooth finite-energy solenoidal velocity fields. This representation preserves the $r^{|m|+2s}$ pole series, renders toroidal and poloidal velocities orthogonal in the energy norm (\ref{eq:energy_ip}) \citep[\S\,2.2]{lee2025transient} and converts (\ref{eq:lamb_form}) directly into the two-component standard eigenvalue problem
\begin{equation}\label{eq:tp_evp}
\left(\mathcal{L}_{m\kappa}^\nu - \sigma\right)\tilde{\boldsymbol{\wp}} = \boldsymbol{0}, \qquad \mathcal{L}_{m\kappa}^\nu \equiv \mathcal{L}_{m\kappa}^0 + \frac{1}{\Rey}\nabla_{m\kappa}^2, \qquad \mathcal{L}_{m\kappa}^0\tilde{\boldsymbol{\wp}} \equiv \mathbb{P}_{m\kappa}\!\left(\bar{\boldsymbol{U}} \times \tilde{\boldsymbol{\omega}} - \bar{\boldsymbol{\omega}} \times \tilde{\boldsymbol{u}}\right).
\end{equation}

\begin{figure}
\centering
\includegraphics[width=0.54\textwidth]{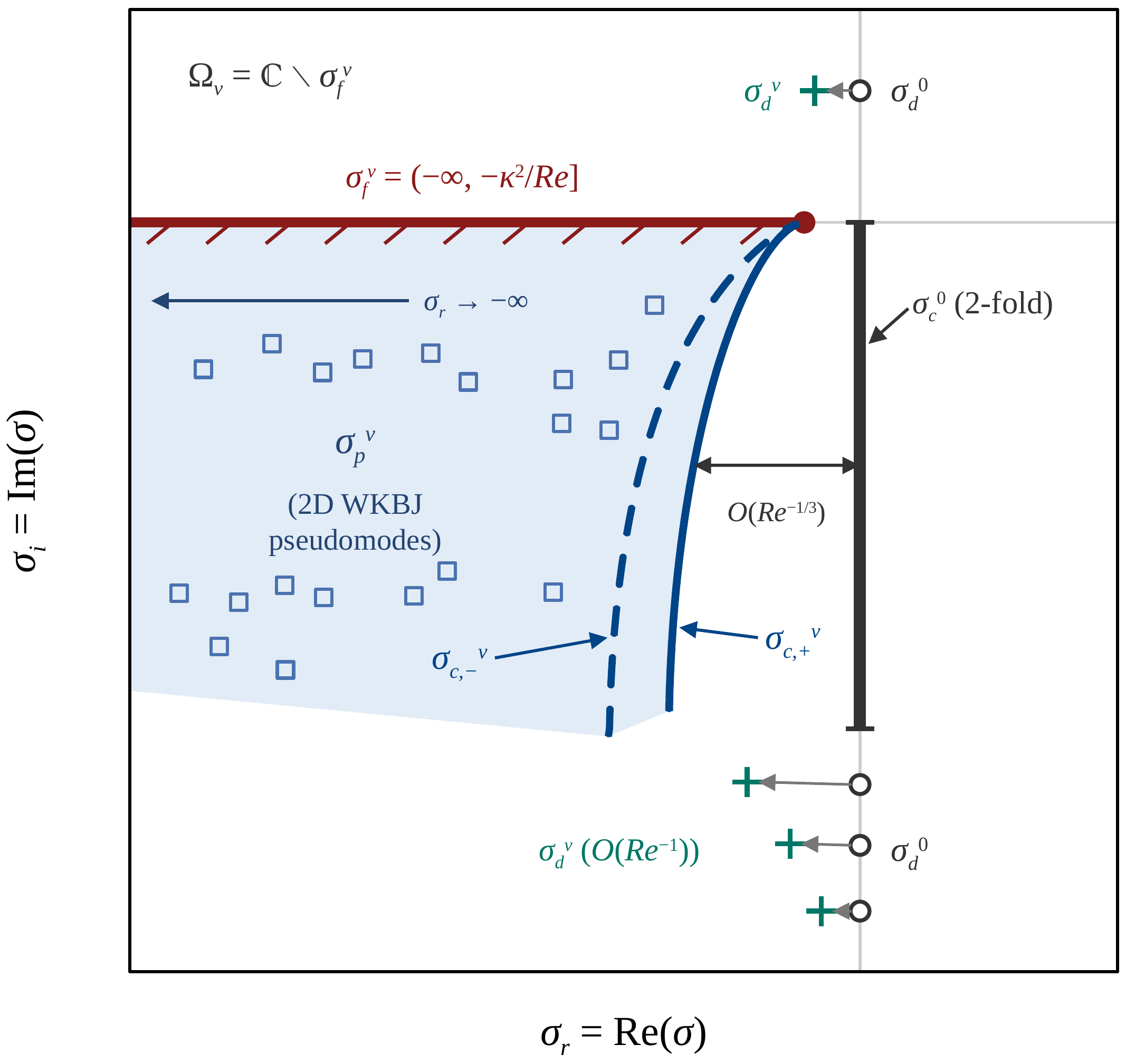}
\caption{Schematic of the spectral structure for linearised $q$-vortex perturbations at $\Rey \gg 1$ in the complex growth-rate plane $\sigma = \sigma_r + \rmi\sigma_i$ \citep[cf.][figure~4\textit{b}]{lee2023linear}, contrasting isolated discrete Kelvin modes ($\sigma_d^\nu \in \Sigma_{\mathrm{pt}}^\nu$), the non-decaying free-stream continuous spectrum $\sigma_f^\nu = (-\infty, -\kappa^2/\Rey]$, the semi-infinite potential wavepacket pseudospectral strip ($\sigma_p^\nu \subset \Omega_\nu$, extending to $\sigma_r \to -\infty$) and the two bifurcated viscous critical-layer curves ($\sigma_{c,\pm}^\nu$, dashed for $\sigma_{c,-}^\nu$ and solid for $\sigma_{c,+}^\nu$) shifted by $O(|\Phi_c'|^{2/3}\Rey^{-1/3})$ from the inviscid critical-layer segment $\sigma_c^0 \subset \rmi\mathbb{R}$.}
\label{fig:topology}
\end{figure}

Because $\mathcal{L}_{m\kappa}^\nu$ acts on an unbounded radial domain and is non-normal (i.e. base-flow shear renders its eigenmodes non-orthogonal in kinetic energy), three spectral sets must be distinguished at any fixed $\Rey > 0$ \citep{grosch1978continuous, kato1995perturbation, trefethen2005spectra}, as depicted in figure~\ref{fig:topology}.
\begin{enumerate}
\item The \textit{exact $L^2$ point spectrum} $\Sigma_{\mathrm{pt}}^\nu$ consists of growth rates $\sigma \in \mathbb{C}$ supporting a non-zero finite-energy eigenmode $E(\tilde{\boldsymbol{u}}) < \infty$ that satisfies (\ref{eq:prim_sys})--(\ref{eq:tp_evp}) with zero residual (such as isolated discrete Kelvin waves $\sigma_d^\nu$).
\item The \textit{free-stream continuous spectrum} (forming the essential spectrum of non-decaying far-field waves) and its open, connected complement $\Omega_\nu$ are defined by \citep{grosch1978continuous, fabre2006kelvin, mao2011continuous}
\begin{equation}\label{eq:omega_nu}
\sigma_f^\nu \equiv \left(-\infty, -\frac{\kappa^2}{\Rey}\right], \qquad \Omega_\nu \equiv \mathbb{C} \setminus \sigma_f^\nu, \qquad \beta(\sigma) \equiv \sqrt{\kappa^2 + \sigma\Rey} \quad (\Real\,\beta > 0 \text{ on } \Omega_\nu).
\end{equation}
Along $\sigma_f^\nu$, $\beta(\sigma)$ becomes purely imaginary and disturbances oscillate sinusoidally all the way to $r \to \infty$ with infinite total energy, placing them outside $\mathcal{H}_{m\kappa}$.
\item For any tolerance $\varepsilon > 0$, the \textit{$\varepsilon$-pseudospectrum} $\sigma_\varepsilon(\mathcal{L}_{m\kappa}^\nu)$ is the region where the resolvent operator $R(\sigma; \mathcal{L}_{m\kappa}^\nu) \equiv (\mathcal{L}_{m\kappa}^\nu - \sigma)^{-1}$ has energy norm at least $\varepsilon^{-1}$, or equivalently where there exists a unit-energy flow pattern ($E(\tilde{\boldsymbol{u}}) = 1$) whose equation residual satisfies $\|(\mathcal{L}_{m\kappa}^\nu - \sigma)\tilde{\boldsymbol{u}}\|_E \le \varepsilon$ \citep{trefethen2005spectra}. Physically, a disturbance with $\varepsilon = 10^{-16}$ is not an exact eigenmode if $\|(\mathcal{L}_{m\kappa}^\nu - \sigma)\tilde{\boldsymbol{u}}\|_E > 0$, yet in an experiment over finite observation times or in double-precision floating-point arithmetic ($\varepsilon_{\mathrm{mach}} \approx 2.22 \times 10^{-16}$) it mimics a normal mode until its wavepacket disperses.
\end{enumerate}

\section{Why the potential family consists solely of approximate pseudomodes}\label{sec:potential}

\subsection{Boundary-matching count and kinetic-energy growth limit}\label{sec:wronskian_subspaces}

To decide whether the two-dimensional potential family $\sigma_p^\nu$ computed in matrix discretisations \citep{mao2011continuous, bolle2021linear, lee2023linear} can contain an area of exact finite-energy eigenvalues, we count the physical boundary conditions of the viscous radial system at fixed $\Rey \in (0, \infty)$. Introducing the poloidal vorticity scalar $\tilde{\vartheta} \equiv -\nabla_{m\kappa}^2\tilde{\chi}$ in (\ref{eq:tp_evp}) writes the viscous eigenvalue equations as three coupled second-order radial differential equations for $(\tilde{\psi}, \tilde{\chi}, \tilde{\vartheta})$, giving a total differential order of six with smooth coefficients across $(0, \infty)$ \citep[Appendix~B]{mao2011continuous}. At each $\sigma \in \mathbb{C}$, the general local solution therefore contains six arbitrary constants that must be fixed at $r = 0$ and $r \to \infty$.
\begin{enumerate}
\item Near the vortex centreline ($r \to 0^+$), Frobenius series analysis of the sixth-order cylindrical system shows that three independent solutions satisfy smooth pole regularity ($\tilde{\psi}, \tilde{\chi}, \tilde{\vartheta} \sim r^{|m|}$ for $|m| \ge 1$, and $\tilde{u}_r, \tilde{u}_\phi \sim r$, $\tilde{u}_z \sim 1$ for $m = 0$). The remaining three solutions blow up at the axis as $r^{-|m|-1}$ or $\ln r$ with infinite local enstrophy \citep{ash1995vortex, matsushima1997unbounded, mao2011continuous}. The axis-regular solutions therefore span a three-dimensional subspace $\mathcal{V}_0(\sigma)$ that depends analytically on $\sigma$ across the entire complex plane.
\item Far from the vortex core ($r \to \infty$), where $\Omega(r) = O(r^{-2})$ and $\bar{\omega}_z, \bar{U}_z = O(\rme^{-r^2})$ vanish, rescaling by $r^{1/2}$ reduces the system to its constant-coefficient ambient viscous limit with six asymptotic exponential rates $\{\pm|\kappa|, \pm\beta(\sigma), \pm\beta(\sigma)\}$ \citep[pp.~17--21]{fabre2006kelvin, mao2011continuous}. Throughout the cut plane $\Omega_\nu = \mathbb{C} \setminus \sigma_f^\nu$, $\Real\,\beta(\sigma) > 0$ holds, separating the six far-field behaviours into three exponentially decaying finite-energy modes ($r^{-1/2}\rme^{-|\kappa|r}$ and $r^{-1/2}\rme^{-\beta(\sigma)r}$) and three unphysical exponentially growing modes. By standard asymptotic ODE perturbation theory \citep{kato1995perturbation}, the three decaying modes span a three-dimensional subspace $\mathcal{V}_\infty(\sigma)$ varying analytically with $\sigma \in \Omega_\nu$.
\end{enumerate}

For a complex growth rate $\sigma \in \Omega_\nu$ to be an exact eigenvalue in $\Sigma_{\mathrm{pt}}^\nu$, a non-zero disturbance in $\mathcal{V}_0(\sigma)$ must connect smoothly at any chosen interior radius $r_0 > 0$ (e.g. $r_0 = 1$) to a decaying disturbance in $\mathcal{V}_\infty(\sigma)$. Because three basis states from $\mathcal{V}_0(\sigma)$ and three basis states from $\mathcal{V}_\infty(\sigma)$ meet inside a six-dimensional state space $\mathbb{C}^6$ (recording $\tilde{\psi}, \tilde{\chi}, \tilde{\vartheta}$ and their first radial derivatives at $r_0$), a non-zero global match exists if and only if their $6 \times 6$ Wronskian determinant $W(\sigma; \Rey)$ vanishes.

To exclude the degenerate possibility that $W(\sigma; \Rey)$ vanishes across all $\sigma \in \Omega_\nu$, we use the physical kinetic-energy budget of the disturbance (the cylindrical Reynolds--Orr energy equation; \citealp{schmid2001stability, bolle2021linear}). Taking the real part of the inner product (\ref{eq:energy_ip}) of (\ref{eq:prim_r})--(\ref{eq:prim_z}) with $\tilde{\boldsymbol{u}}$, pressure work integrates to zero by incompressibility (\ref{eq:prim_cont}) and mean advection performs no net work. This yields a direct balance between energy extraction from base-flow strain and viscous dissipation given by
\begin{equation}\label{eq:energy_bound}
\Real(\sigma)\,E(\tilde{\boldsymbol{u}}) = -\langle \tilde{\boldsymbol{u}}, \mathsfbi{S}\tilde{\boldsymbol{u}} \rangle_E - \frac{1}{\Rey}\mathcal{D}_{m\kappa}(\tilde{\boldsymbol{u}}) \le \left(M_{\mathrm{strain}} - \frac{\kappa^2}{\Rey}\right) E(\tilde{\boldsymbol{u}}).
\end{equation}
Here $\mathsfbi{S}(r)$ is the symmetric rate-of-strain tensor of the $q$-vortex, whose maximum local stretching rate $M_{\mathrm{strain}} \equiv \sup_{r>0} \frac{1}{2}\sqrt{(r\,\rmd\Omega/\rmd r)^2 + (\rmd\bar{U}_z/\rmd r)^2}$ is finite ($M_{\mathrm{strain}} \approx 0.3989$ for the Lamb--Oseen vortex and $0.4125$ for $q = 4.0$; \citealp[\S\,4]{bolle2021linear}), while $\mathcal{D}_{m\kappa}(\tilde{\boldsymbol{u}}) \equiv \int_0^\infty |\bnabla_{m\kappa}\times\tilde{\boldsymbol{u}}|^2 r\,\rmd r \ge \kappa^2 E(\tilde{\boldsymbol{u}}) > 0$ is the positive-definite viscous dissipation rate.

\subsection{Isolation of exact eigenvalues and WKBJ wavepacket residuals}\label{sec:wronskian_thm}

Combining the $6 \times 6$ boundary-matching determinant with the energy upper bound (\ref{eq:energy_bound}) and established semiclassical wavepacket theory \citep{davies1999semiclassical, dencker2004pseudospectra, trefethen2005wavepacket, mao2011continuous} yields our first main result.

\begin{theorem}[Isolation of exact viscous eigenvalues and pseudomode status of $\sigma_p^\nu$]\label{thm:no_2d_spectrum}
Fix any finite $\Rey \in (0, \infty)$, $m \in \mathbb{Z}$, $\kappa \in \mathbb{R} \setminus \{0\}$ and $q \in (\mathbb{R} \setminus \{0\}) \cup \{\infty\}$.
\begin{enumerate}
\item Outside the free-stream continuous spectrum $\sigma_f^\nu = (-\infty, -\kappa^2/\Rey]$, exact finite-energy eigenvalues $\Sigma_{\mathrm{pt}}^\nu \cap \Omega_\nu$ coincide with the zeros of the analytic $6 \times 6$ boundary-matching Wronskian $W(\sigma; \Rey)$, which satisfies $W(\sigma; \Rey) \neq 0$ for all $\Real(\sigma) > M_{\mathrm{strain}} - \kappa^2/\Rey$. Consequently, $\Sigma_{\mathrm{pt}}^\nu \cap \Omega_\nu$ consists of at most isolated points with empty two-dimensional interior and zero planar area, and no two-dimensional region $\sigma_p^\nu \subset \Omega_\nu$ can consist of exact eigenvalues.
\item At high Reynolds numbers ($\Rey \gg 1$), let $\sigma = \mathcal{L}_{\mathrm{sym}}(\beta_*, r_*) \in \sigma_p^\nu \setminus \Sigma_{\mathrm{pt}}^\nu$ lie inside the potential region defined by the local WKBJ radial dispersion symbol ($\partial_r \mapsto \rmi\beta_*\Rey^{1/2}$, $\beta_* \in \mathbb{R} \setminus \{0\}$) under the semiclassical twist condition $\tau_* \equiv -\Imag(\partial_r\mathcal{L}_{\mathrm{sym}}/\partial_\beta\mathcal{L}_{\mathrm{sym}})_{(\beta_*, r_*)} > 0$ \citep{davies1999semiclassical, trefethen2005wavepacket}. Then $\sigma$ supports a Gaussian-enveloped wavepacket $u_{\mathrm{wp}} \in \mathcal{H}_{m\kappa}$ of radial width $O(\Rey^{-1/4})$ localised around $r = r_*$ that obeys the two-sided residual bound
\begin{equation}\label{eq:res_sandwich}
0 < \left\|R\!\left(\sigma; \mathcal{L}_{m\kappa}^\nu\right)\right\|^{-1} = \inf_{\|\tilde{\boldsymbol{u}}\|_E = 1}\left\|\left(\mathcal{L}_{m\kappa}^\nu - \sigma\right)\tilde{\boldsymbol{u}}\right\|_E \le \frac{\left\|\left(\mathcal{L}_{m\kappa}^\nu - \sigma\right)u_{\mathrm{wp}}\right\|_E}{\|u_{\mathrm{wp}}\|_E} \le C\,\rme^{-c\Rey^{1/2}},
\end{equation}
for positive constants $C, c$ independent of $\Rey$.
\end{enumerate}
\end{theorem}

\begin{proof}
At any $\sigma \in \Omega_\nu$ with $\Real(\sigma) > M_{\mathrm{strain}} - \kappa^2/\Rey$, inequality (\ref{eq:energy_bound}) prohibits any non-zero finite-energy eigenmode, forcing $\mathcal{V}_0(\sigma) \cap \mathcal{V}_\infty(\sigma) = \{\boldsymbol{0}\}$ and hence $W(\sigma; \Rey) \neq 0$ across that entire right half-plane. Because $W(\cdot; \Rey)$ is complex-analytic on the connected open domain $\Omega_\nu$ and is non-zero on that half-plane, the classical identity theorem of complex analysis dictates that its zeros cannot accumulate at any point of $\Omega_\nu$. Thus $\Sigma_{\mathrm{pt}}^\nu \cap \Omega_\nu$ is a discrete point set of zero planar area, establishing claim~(i) and the strict lower bound $0 < \|R(\sigma; \mathcal{L}_{m\kappa}^\nu)\|^{-1}$ at each $\sigma \in \sigma_p^\nu \setminus \Sigma_{\mathrm{pt}}^\nu$ \citep[Theorem~IV.5.26]{kato1995perturbation}. For claim~(ii), eliminating $\tilde{u}_r$ and $\tilde{p}$ in (\ref{eq:prim_sys}) at semiclassical scale $h \equiv \Rey^{-1/2} \ll 1$ as in \citet[\S\,2]{mao2011continuous} and applying the established WKBJ wavepacket construction of \citet{davies1999semiclassical}, \citet{dencker2004pseudospectra} and \citet{trefethen2005wavepacket} around $r = r_*$ produces a smoothly truncated trial packet $u_{\mathrm{wp}}$ with envelope
\begin{equation}\label{eq:wkbj_gaussian}
|u_{\mathrm{wp}}(r)| \propto \exp\!\left(-\frac{\tau_*}{2}\Rey^{1/2}(r - r_*)^2\right),
\end{equation}
whose radial width scales as $\Delta r_{\mathrm{wp}} = O(\Rey^{-1/4})$ and whose equation residual is bounded above by $C\,\rme^{-c\Rey^{1/2}}$ due to real-analyticity of the $q$-vortex profile near $r_*$, yielding (\ref{eq:res_sandwich}).
\end{proof}

For fluid mechanists and experimentalists, Theorem~\ref{thm:no_2d_spectrum} resolves two longstanding points of confusion surrounding the potential family $\sigma_p^\nu$. First, why does $\sigma_p^\nu$ form a semi-infinite two-dimensional strip extending to $\sigma_r \to -\infty$ that numerical eigensolvers fill with scattered eigenvalues if no exact eigenvalues reside there? Because $\mathcal{L}_{\mathrm{sym}}(\beta_*, r_*) \sim -\beta_*^2 - \rmi\omega_c(r_*)$ as $|\beta_*| \to \infty$ at each $r_* \in (0, \infty)$ while $\tau_*$ vanishes only on the horizontal boundary lines $r_* \to \infty$ ($\sigma_f^\nu$) and $r_* = 0$, $\sigma_p^\nu$ spans unboundedly toward $\sigma_r \to -\infty$ without pinching to zero thickness \citep[\S\,6.2]{mao2011continuous}, truncated on the left in finite-$M$ calculations only by the grid wavenumber cutoff. An eigenvalue of a perturbed matrix $\mathcal{L}_{m\kappa}^\nu + \mathsfbi{E}$ with $\|\mathsfbi{E}\| \le \varepsilon$ can appear at any point of the $\varepsilon$-pseudospectrum \citep{trefethen2005spectra}. Once $C\,\rme^{-c\Rey^{1/2}}$ falls below double-precision machine roundoff ($\varepsilon_{\mathrm{mach}} \approx 2.22 \times 10^{-16}$, which already occurs at $\Rey = 10^4$), roundoff or truncation errors scatter numerical eigenvalues across $\sigma_p^\nu$ that shift erratically with grid resolution \citep{lee2023linear}. Second, contrary to \citet[p.~17]{bolle2021linear}, these potential modes are not the viscous counterparts of inviscid critical-layer modes: (\ref{eq:wkbj_gaussian}) describes a local $O(\Rey^{-1/4})$ wavepacket with free radial wavenumber $\beta_*$ decaying rapidly away from $r_*$, lacking the global core-and-exterior velocity structure of an inviscid critical-layer disturbance.

\section{Viscous critical-layer branches as matched asymptotic eigensolutions}\label{sec:critlayer}

\subsection{Physical origin of two-fold inviscid degeneracy across the resonant shell}\label{sec:frobenius}

Unlike the transient wavepackets of $\sigma_p^\nu$, the viscous critical-layer curves $\sigma_c^\nu$ descend directly from the inviscid critical-layer continuous spectrum $\sigma_c^0$. Setting viscosity to zero ($\Rey^{-1} = 0$) in (\ref{eq:prim_sys}) and expressing $\tilde{u}_\phi$, $\tilde{u}_z$ and $\tilde{p}$ in terms of the radial velocity $\tilde{u}_r$ leads directly to the classical second-order radial equation of \citet{howard1962hydrodynamic} \citep[see also][equation~(4.3)]{lee2023linear},
\begin{equation}\label{eq:howard_gupta}
\gamma^2\frac{\rmd}{\rmd r}\left(\frac{r}{\kappa^2 r^2 + m^2}\frac{\rmd(r\tilde{u}_r)}{\rmd r}\right) - \left[\gamma^2 + a(r)\gamma + b(r)\right]\tilde{u}_r = 0,
\end{equation}
where the real base-flow coefficients $a(r)$ and $b(r)$ are given by
\begin{equation}\label{eq:hg_coeffs}
a(r) \equiv r\frac{\rmd}{\rmd r}\left[\frac{r}{\kappa^2 r^2 + m^2}\left(\frac{\rmd\omega_c}{\rmd r} + \frac{2m\Omega(r)}{r}\right)\right], \quad b(r) \equiv \frac{2\kappa r\Omega(r)}{\kappa^2 r^2 + m^2}\left(m\frac{\rmd\bar{U}_z}{\rmd r} - \kappa r\bar{\omega}_z(r)\right).
\end{equation}

When $\sigma$ takes an imaginary value $\sigma_c^{(0)}(r_c) \equiv -\rmi\omega_c(r_c) \in \sigma_c^0$ matching the base-flow advection frequency at an interior radius $r_c \in (0, \infty)$, the Doppler factor $\gamma(r; \sigma_c^{(0)})$ vanishes at $r = r_c$ with local Doppler shear $\Phi_c' \equiv \rmd\omega_c/\rmd r|_{r_c} = m\,\rmd\Omega/\rmd r|_{r_c} + \kappa\,\rmd\bar{U}_z/\rmd r|_{r_c}$. Whenever $m$ and $\kappa/q$ share the same sign (including all non-axisymmetric modes of the Lamb--Oseen vortex and axisymmetric $m = 0$ modes at finite $q$), $\omega_c(r)$ is strictly monotonic with $\Phi_c' \neq 0$ for all $r_c > 0$. Because $\gamma^2$ scales the highest derivative in (\ref{eq:howard_gupta}), the resonant cylindrical shell $r = r_c$ acts in an inviscid fluid as an internal singular surface that decouples the inner core region $(0, r_c)$ from the exterior region $(r_c, \infty)$, as summarised in the following lemma.

\begin{lemma}[Two-fold inviscid critical-layer degeneracy across $r = r_c$]\label{lem:frobenius}
Let $r_c \in (0, \infty)$ be a simple resonant radius at $\sigma_c^{(0)}(r_c) = -\rmi\omega_c(r_c) \in \sigma_c^0$ with $\Phi_c' \neq 0$ and $\omega_c(r) \neq \omega_c(r_c)$ for $r \neq r_c$ ($\kappa \neq 0$).
\begin{enumerate}
\item Near $r = r_c$, Frobenius solutions $\tilde{u}_r(r) \sim |r - r_c|^d$ of (\ref{eq:howard_gupta}) obey the indicial equation
\begin{equation}\label{eq:indicial}
d(d - 1) + J_q(r_c) = 0, \qquad J_q(r_c) = \frac{2\kappa\Omega(r_c)\left(\kappa\bar{\omega}_z(r_c) - (m/r_c)\bar{U}_{z,c}'\right)}{(\Phi_c')^2},
\end{equation}
with roots $d_\pm = \frac{1}{2} \pm \sqrt{\frac{1}{4} - J_q(r_c)}$ ($d_+ + d_- = 1$, acquiring a $\ln|r - r_c|$ factor when $J_q(r_c) = \frac{1}{4}$), where $\bar{U}_{z,c}' \equiv \rmd\bar{U}_z/\rmd r|_{r_c}$ and the tangential velocities blow up as $\tilde{u}_\phi, \tilde{u}_z \sim |r - r_c|^{d_\pm - 1} \notin L^2(r_c - \epsilon, r_c + \epsilon)$.
\item Equation (\ref{eq:howard_gupta}) possesses a unique real-valued axis-regular solution $\psi_0(r; r_c)$ on the inner core $(0, r_c)$ ($r\psi_0 \sim r^{|m|}$ for $m \neq 0$, $r^2$ for $m = 0$) and a unique real-valued exponentially decaying solution $\psi_\infty(r; r_c) \sim r^{-1/2}\rme^{-|\kappa|r}$ on the exterior region $(r_c, \infty)$. Extending each by zero across the resonant surface $r = r_c$ yields two linearly independent one-sided singular continuum modes
\begin{equation}\label{eq:one_sided_modes}
\phi_{\mathrm{in}}^{(0)}(r; r_c) \equiv \psi_0(r; r_c)\,\mathbf{1}_{(0, r_c)}(r), \qquad \phi_{\mathrm{out}}^{(0)}(r; r_c) \equiv \psi_\infty(r; r_c)\,\mathbf{1}_{(r_c, \infty)}(r),
\end{equation}
which span an exact two-fold degenerate singular eigenspace at each $\sigma_c^{(0)}(r_c) \in \sigma_c^0$.
\end{enumerate}
\end{lemma}

The local Frobenius indicial relation (\ref{eq:indicial}) and its spiral-oscillatory ($J_q > \frac{1}{4}$, where $d_\pm = \frac{1}{2} \pm \rmi\mu_c$) versus power-law ($J_q < \frac{1}{4}$) regimes follow directly from standard Frobenius series substitution \citep{drazin2004hydrodynamic}. Equation (\ref{eq:indicial}) coincides with equations~(12)--(13) of \citet{ledizes2004viscous} ($J_q = -K_c$) and, in the pure-swirl limit $q = \infty$, with equation~(3.19) of \citet{gallay2020spectral}. Physically, $J_q(r_c)$ acts as a local Richardson number for swirling shear flow \citep{howard1962hydrodynamic, drazin2004hydrodynamic}, comparing epicyclic centrifugal restoring stiffness against local Doppler shear $(\Phi_c')^2$. Similarly, the uniqueness of $\psi_0$ on $(0, r_c)$ and $\psi_\infty$ on $(r_c, \infty)$ and their distributional decoupling into the two one-sided continuum modes (\ref{eq:one_sided_modes}) are established by the Sturm--Liouville boundary analysis of \citet{case1960stability}, \citet{roy2014linearized} and \citet[Lemmas~3.1 and 3.7]{gallay2020spectral}, and their proof is omitted here. Notice that Lemma~\ref{lem:frobenius}(ii) explains why inviscid spectral computations produce close eigenvalue pairs along $\sigma_c^0$ \citep[\S\,5.3]{lee2023linear}: finite-$M$ polynomial projection slightly smooths the singular surface at $r = r_c$ and weakly couples the degenerate inner-core mode $\phi_{\mathrm{in}}^{(0)}$ and exterior mode $\phi_{\mathrm{out}}^{(0)}$.

\subsection{Inner $O(\Rey^{-1/3})$ diffusive balance and matched viscous branches}\label{sec:koppel}

When small kinematic viscosity ($\Rey \gg 1$) is present, molecular diffusion prohibits an abrupt jump across $r = r_c$ and smooths the singular $|r - r_c|^{d_\pm - 1}$ tangential shear across a thin cylindrical layer of thickness $\delta \ll 1$, written in stretched radial coordinate $\eta \equiv (r - r_c)/\delta = O(1)$ with eigenvalue shift $\sigma - \sigma_c^{(0)}(r_c) = \epsilon_\sigma\Lambda$ ($\Lambda = O(1)$). Near $r = r_c$, local Doppler advection and radial viscous diffusion scale as
\begin{equation}\label{eq:inner_balance}
\sigma + \rmi\omega_c(r) \approx \epsilon_\sigma\Lambda + \rmi\Phi_c'\delta\eta, \qquad \frac{1}{\Rey}\nabla_{m\kappa}^2 \approx \frac{1}{\Rey\,\delta^2}\frac{\rmd^2}{\rmd\eta^2},
\end{equation}
while tangential wavenumber diffusion $-\Rey^{-1}k_{\mathrm{eff}}^2(r_c) \equiv -\Rey^{-1}(\kappa^2 + m^2/r_c^2)$ is negligible inside the thin layer by a factor of $O(\delta^2)$. Balancing convective detuning $|\Phi_c'|\delta$, eigenvalue shift $\epsilon_\sigma$ and radial diffusion $(\Rey\delta^2)^{-1}$ simultaneously so that the inner layer both resolves the $r = r_c$ singularity and matches algebraically onto $\{\phi_{\mathrm{in}}^{(0)}, \phi_{\mathrm{out}}^{(0)}\}$ \citep{lin1955hydrodynamic, maslowe1986critical, bender1999advanced} fixes $\delta$ and $\epsilon_\sigma$ uniquely as
\begin{equation}\label{eq:cl_scales}
\delta(r_c; \Rey) = \left(|\Phi_c'(r_c)|\,\Rey\right)^{-1/3}, \qquad \sigma - \sigma_c^{(0)}(r_c) = |\Phi_c'(r_c)|^{2/3}\Rey^{-1/3}\Lambda.
\end{equation}

\begin{figure}
\centering
\includegraphics[width=0.525\textwidth]{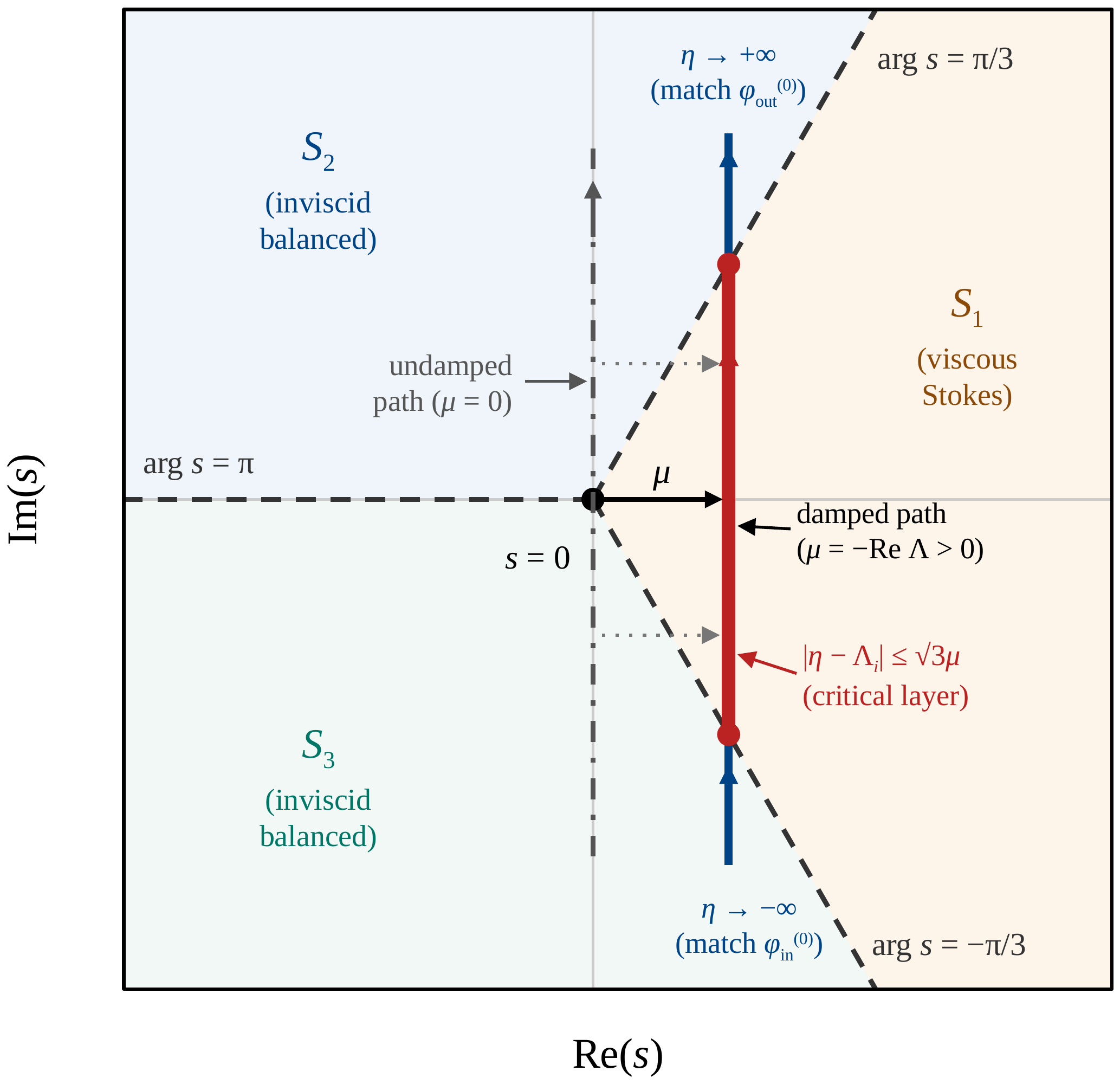}
\caption{Schematic of the inner critical-layer Stokes geometry for (\ref{eq:koppel_eq}) in the complex $s$-plane, showing the viscous Stokes sector $S_1$ ($-\upi/3 < \arg s < \upi/3$) and balanced inviscid sectors $S_2$ and $S_3$ separated by the $\Real(s^{3/2}) = 0$ rays $\arg s = \pm\upi/3, \upi$. For real physical radius $\eta = (r - r_c)/\delta \in (-\infty, \infty)$ ($\Phi_c' < 0$), viscous damping ($\mu \equiv -\Real\,\Lambda > 0$) shifts the vertical undamped path ($\Real\,s = 0$, dash-dotted) rightward to the vertical trajectory $s(\eta; \Lambda) = \mu + \rmi(\eta - \Lambda_i)$ traversing $S_3 \to S_1 \to S_2$.}
\label{fig:stokes}
\end{figure}

Rescaling (\ref{eq:prim_sys}) within $\eta = (r - r_c)/\delta$ (where continuity and radial cyclostrophic balance $-2\Omega_c\tilde{u}_\phi + \partial_r\tilde{p} \approx 0$ set $\tilde{u}_r, \tilde{p} = O(\delta)$ compared with $O(1)$ tangential velocities $\tilde{u}_\phi, \tilde{u}_z$) and introducing the complex inner variable $s(\eta; \Lambda) \equiv -\Lambda - \rmi\,\sgn(\Phi_c')\,\eta$ reduces the inner critical-layer equations to the sixth-order inner critical-layer equation for the stretched pressure $\bar{p}_1(s)$,
\begin{equation}\label{eq:koppel_eq}
\left(\frac{\rmd^2}{\rmd s^2} - s\right)^2\frac{\rmd^2\bar{p}_1}{\rmd s^2} = -J_q(r_c)\,\bar{p}_1(s),
\end{equation}
whose algebraic elimination from the cylindrical momentum equations is established in \citet[\S\,3, equations~(21)--(25)]{ledizes2004viscous} \citep[cf.][]{koppel1964stability}. Since the viscous differential factor $\rmd^2/\rmd s^2 - s$ in (\ref{eq:koppel_eq}) is of Airy type, large-$|s|$ viscous WKBJ solutions vary exponentially as $\exp(\pm\frac{2}{3}s^{3/2})$ \citep{lin1955hydrodynamic, bender1999advanced, drazin2004hydrodynamic}. Along the three rays $\arg s = -\upi/3$, $\upi/3$ and $\upi$ where $\Real(s^{3/2}) = 0$, these exponentials are purely oscillatory and divide the complex $s$-plane into three $2\upi/3$ Stokes sectors depicted in figure~\ref{fig:stokes}: the viscous sector $S_1$ ($\Real\,s^{3/2} > 0$) and two balanced inviscid sectors $S_2$ and $S_3$ ($\Real\,s^{3/2} < 0$), where the decaying inner solutions match algebraically onto the outer Frobenius profiles. Because the physical radial coordinate $\eta = (r - r_c)/\delta$ is purely real, varying $\eta$ from $-\infty$ to $+\infty$ traces a vertical straight line in the complex $s$-plane ($s = \mu + \rmi(\eta - \Lambda_i)$ for $\Phi_c' < 0$ and $\Lambda = -\mu + \rmi\Lambda_i$). Without viscous damping ($\mu = -\Real\,\Lambda = 0$), this path runs along the imaginary axis $\Real\,s = 0$ directly through the inviscid singularity $s = 0$, whereas viscous damping ($\mu > 0$) shifts the vertical line rightward to $\Real\,s = \mu$, entering from $S_3$ ($\eta \to -\infty$), passing through $S_1$ across $|\eta - \Lambda_i| \le \sqrt{3}\mu$ and exiting into $S_2$ ($\eta \to +\infty$).

\begin{theorem}[Matched existence and outer-tail inheritance of $\sigma_{c,\pm}^\nu$]\label{thm:koppel_matching}
Let $r_c \in (0, \infty)$ be any simple resonant radius ($\Phi_c' \neq 0$) in the asymptotic limit $\Rey \to \infty$.
\begin{enumerate}
\item Eliminating four purely viscous solutions of (\ref{eq:koppel_eq}) that grow exponentially as $\eta \to -\infty$ or $\eta \to +\infty$ retains a two-dimensional balanced inner subspace matching $|r - r_c|^{d_\pm}$, which matches onto $\mathrm{span}\{\phi_{\mathrm{in}}^{(0)}, \phi_{\mathrm{out}}^{(0)}\}$ to select two continuous damped viscous critical-layer branches
\begin{equation}\label{eq:two_branches_asymp}
\sigma_{c,\pm}^\nu(r_c; \Rey) = -\rmi\omega_c(r_c) + |\Phi_c'(r_c)|^{2/3}\Rey^{-1/3}\Lambda_\pm(r_c) + O(\Rey^{-2/3}), \qquad \Real\,\Lambda_\pm(r_c) < 0.
\end{equation}
\item Because viscous damping $\mu_\pm \equiv -\Real\,\Lambda_\pm(r_c) > 0$ shifts the real-$\eta$ path across the oscillatory Stokes sector $S_1$ ($-\upi/3 < \arg s < \upi/3$ in figure~\ref{fig:stokes}), each unit-peak normalised mode exhibits rapid $O(\Rey^{-1/3})$ inner oscillations around $r_c$ while inheriting the smooth outer inviscid profiles $\phi_{\mathrm{in}}^{(0)}$ and $\phi_{\mathrm{out}}^{(0)}$ at relative amplitude $\exp(-\frac{2}{3}|\Real\,\Lambda_\pm|^{3/2})$.
\end{enumerate}
\end{theorem}

\begin{proof}
By the Laplace-contour steepest-descent analysis of \citet{koppel1964stability} and \citet[equations~(26)--(38)]{ledizes2004viscous}, four of the six fundamental solutions of (\ref{eq:koppel_eq}) are purely viscous WKBJ modes behaving as $s^{\gamma/2 - 1/4}\exp(\pm\frac{2}{3}s^{3/2})$ ($\gamma_\pm = -1 - d_\pm$). These four modes grow super-exponentially into the outer inviscid regions ($r < r_c$ or $r > r_c$) along real $\eta \to \pm\infty$ and must vanish for a finite-energy disturbance. The remaining two balanced solutions decay algebraically as $s^{d_\pm}/\Gamma(1 + d_\pm)$ across $S_2 \cup S_3$, matching $\{\phi_{\mathrm{in}}^{(0)}, \phi_{\mathrm{out}}^{(0)}\}$ through a two-state coupling matrix that yields (\ref{eq:two_branches_asymp}) (derived in closed secular form in \S\,\ref{sec:perturbation}). Along the shifted vertical trajectory $s(\eta; \Lambda) = \mu + \rmi(\eta - \Lambda_i)$ ($\Phi_c' < 0$, $\mu = -\Real\,\Lambda > 0$, $\Lambda_i = \Imag\,\Lambda$ in figure~\ref{fig:stokes}, with $\Phi_c' > 0$ traversing the same line in reverse) \citep{langer1931asymptotic, lin1961mathematical}, the path passes closest to $s = 0$ at $s = \mu$ ($\eta = \Lambda_i$) inside $S_1$. There the dominant inner WKBJ exponential $\exp(+\frac{2}{3}s^{3/2})$ attains peak modulus $\exp(+\frac{2}{3}\mu^{3/2})$ compared with the $O(1)$ outer Frobenius profiles, establishing claim~(ii). For $\mu \approx 7.3\text{--}8.0$ (\S\,\ref{sec:numerical}), $\exp(-\frac{2}{3}\mu^{3/2}) \sim 10^{-6}\text{--}10^{-5}$ accounts for the small but intact outer inviscid profiles reported by \citet[figure~16]{lee2023linear}.
\end{proof}

Theorem~\ref{thm:koppel_matching} also clarifies how a finite-$M$ spectral collocation matrix samples the continuous curves (\ref{eq:two_branches_asymp}) in practice. In mapped Legendre collocation (\S\,\ref{sec:mlegs_setup}), the radial nodes scale linearly with the map parameter $L > 0$ as $r_j(L) \propto L$. Isolated discrete Kelvin modes ($\sigma_d^\nu \in \Sigma_{\mathrm{pt}}^\nu \cap \Omega_\nu$) are smooth across $[0, \infty)$, and hence their matrix eigenvalues converge exponentially as $O(\rme^{-c(L)\sqrt{M}})$ to fixed points independent of $L$ \citep{kato1995perturbation, matsushima1997unbounded}. By contrast, each critical-layer mode (\ref{eq:two_branches_asymp}) concentrates sharp inner oscillations of width $\delta = (|\Phi_c'|\Rey)^{-1/3}$ around $r_c$. At fixed finite $M$, polynomial projection resolves this thin layer most accurately at critical radii $r_{c,j}(L) \propto L$ located within collocation intervals where the local grid spacing satisfies $\Delta r_j(L) \lesssim \delta$. Varying the map parameter $L$ shifts these resolved critical radii radially at rate $\rmd r_{c,j}/\rmd L = r_{c,j}/L > 0$ and traces the eigenvalues continuously along the two asymptotic curves (\ref{eq:two_branches_asymp}), whereas wavepacket pseudomodes inside $\sigma_p^\nu$ scatter across the $\varepsilon$-pseudospectral region \citep{trefethen2005spectra, lee2023linear}.

\section{Degenerate perturbation theory of the two-branch bifurcation}\label{sec:perturbation}

\subsection{Biorthogonal pairing and regular $O(\Rey^{-1})$ damping of smooth Kelvin waves}\label{sec:adjoint}

Theorem~\ref{thm:koppel_matching} shows that matching across the $O(\Rey^{-1/3})$ diffusive layer selects two viscous critical-layer branches, yet does not by itself expose the physical symmetry breaking that forces $\Lambda_+(r_c) \neq \Lambda_-(r_c)$, nor how that splitting mirrors degenerate perturbation theory in quantum mechanics \citep{landau1977quantum, sakurai2021modern}. Viewing small kinematic viscosity in (\ref{eq:tp_evp}) as an operator perturbation $\mathcal{L}_{m\kappa}^\nu = \mathcal{L}_{m\kappa}^0 + \Rey^{-1}\nabla_{m\kappa}^2$ ($\Rey^{-1} \ll 1$) provides that connection directly. In quantum mechanics, an isolated Hamiltonian is Hermitian, and hence left and right eigenstates coincide. In a sheared swirling flow, however, base-flow strain $\mathsfbi{S}(r)$ renders $\mathcal{L}_{m\kappa}^\nu$ non-Hermitian, requiring perturbations to be projected against left (adjoint) eigenstates defined with respect to the kinetic-energy inner product (\ref{eq:energy_ip}), which quantify spatial receptivity to momentum forcing \citep{schmid2001stability, bolle2021linear, lee2025transient}.

Adopting Dirac bra--ket notation on the kinetic-energy space $\mathcal{H}_{m\kappa}$, we write the pairing between a right velocity disturbance $|\Phi\rangle \equiv \tilde{\boldsymbol{u}}$ and a left (adjoint) velocity state $|\tilde{\Phi}\rangle \equiv \tilde{\boldsymbol{u}}^\dagger$ as
\begin{equation}\label{eq:braket_def}
\langle \tilde{\Phi} | \Phi \rangle \equiv \langle \tilde{\boldsymbol{u}}^\dagger, \tilde{\boldsymbol{u}} \rangle_E = \int_0^\infty \tilde{\boldsymbol{u}}^\dagger(r)^* \bcdot \tilde{\boldsymbol{u}}(r)\,r\,\rmd r, \qquad \langle \tilde{\Phi} | \mathcal{A} | \Phi \rangle \equiv \langle \tilde{\boldsymbol{u}}^\dagger, \mathcal{A}\tilde{\boldsymbol{u}} \rangle_E.
\end{equation}
Integrating $\langle \tilde{\boldsymbol{u}}^\dagger, (\mathcal{L}_{m\kappa}^\nu - \sigma)\tilde{\boldsymbol{u}} \rangle_E$ by parts across $(0, \infty)$ defines the adjoint eigenvalue problem $((\mathcal{L}_{m\kappa}^\nu)^\dagger - \sigma^*)\tilde{\boldsymbol{u}}^\dagger = \boldsymbol{0}$, which inverts the Doppler advection sign and transposes the off-diagonal Coriolis and vortex-stretching couplings in (\ref{eq:prim_sys}) with vanishing boundary terms at $0$ and $\infty$ \citep{schmid2001stability, bolle2021linear}. Away from the critical-layer frequency range, isolated discrete Kelvin waves have no resonant radius ($\gamma(r; \sigma_d^{(0)}) \neq 0$ for all $r \ge 0$) and remain smooth across the entire vortex, yielding the classical non-degenerate viscous damping baseline.

\begin{lemma}[First-order $O(\Rey^{-1})$ viscous shift of smooth discrete Kelvin modes]\label{lem:nondeg_kelvin}
Let $\sigma_d^{(0)} \in \sigma_d^0 \setminus \sigma_c^0$ be a simple isolated inviscid discrete Kelvin eigenvalue of $\mathcal{L}_{m\kappa}^0$ ($\inf_{r \ge 0}|\gamma(r; \sigma_d^{(0)})| > 0$) with smooth right and left eigenstates $|\Phi_d^{(0)}\rangle, |\tilde{\Phi}_d^{(0)}\rangle \in \mathcal{H}_{m\kappa}$ satisfying $\langle \tilde{\Phi}_d^{(0)} | \Phi_d^{(0)} \rangle \neq 0$. As $\Rey \to \infty$, the viscous eigenvalue expands in integer powers of $\Rey^{-1}$ as
\begin{subequations}\label{eq:kelvin_shift}
\begin{align}
\sigma_d^\nu(\Rey) &= \sigma_d^{(0)} + \frac{1}{\Rey}\sigma_d^{(1)} + O(\Rey^{-2}), \label{eq:kelvin_shift_a} \\
\sigma_d^{(1)} &= \frac{\langle \tilde{\Phi}_d^{(0)} | \nabla_{m\kappa}^2 | \Phi_d^{(0)} \rangle}{\langle \tilde{\Phi}_d^{(0)} | \Phi_d^{(0)} \rangle} = -\frac{\langle \bnabla_{m\kappa}\times\tilde{\boldsymbol{u}}_d^{(0)\dagger}, \bnabla_{m\kappa}\times\tilde{\boldsymbol{u}}_d^{(0)} \rangle_E}{\langle \tilde{\boldsymbol{u}}_d^{(0)\dagger}, \tilde{\boldsymbol{u}}_d^{(0)} \rangle_E}. \label{eq:kelvin_shift_b}
\end{align}
\end{subequations}
\end{lemma}

Lemma~\ref{lem:nondeg_kelvin} is the standard first-order biorthogonal Rayleigh--Schr\"odinger shift for an isolated simple eigenvalue of a non-normal operator \citep{kato1995perturbation, schmid2001stability}, and its proof is omitted. Because the unbounded vortex domain has no solid walls requiring $O(\Rey^{-1/2})$ Stokes boundary layers, volumetric dissipation enters directly at $O(\Rey^{-1})$ \citep{ledizes2005asymptotic, fabre2006kelvin, wang2026triadic}.

\subsection{Quantum-mechanical analogy and regularised $2 \times 2$ secular bifurcation}\label{sec:secular_thm}

On the inviscid critical-layer spectrum $\sigma_c^{(0)}(r_c) = -\rmi\omega_c(r_c) \in \sigma_c^0$, Lemma~\ref{lem:nondeg_kelvin} breaks down for two physical reasons at once. First, by Lemma~\ref{lem:frobenius}(ii), each frequency on $\sigma_c^0$ is two-fold degenerate. The inviscid resonant surface $r = r_c$ separates an inner-core state $|\Phi_1^{(0)}\rangle$ supported on $(0, r_c)$ from an exterior state $|\Phi_2^{(0)}\rangle$ supported on $(r_c, \infty)$, analogous to two degenerate quantum states confined to separate regions across a potential barrier \citep{landau1977quantum, sakurai2021modern}. Second, Frobenius analysis of the inviscid adjoint equations around $r = r_c$ yields the adjoint indicial equation $\tilde{\alpha}(\tilde{\alpha} + 1) + J_q(r_c) = 0$ with roots $\tilde{\alpha}_\pm = d_\pm - 1$. Adjoint tangential velocities therefore focus one power more sharply at $r = r_c$ ($\tilde{u}_\phi^{(0)\dagger}, \tilde{u}_z^{(0)\dagger} \sim |r - r_c|^{d_a - 2}$) than direct tangential velocities ($\tilde{u}_\phi^{(0)}, \tilde{u}_z^{(0)} \sim |r - r_c|^{d_b - 1}$), reflecting strong critical-layer receptivity to localised momentum forcing \citep{bolle2021linear, lee2025transient}. Consequently, unregularised inviscid overlap and viscous integrands blow up at $r = r_c$ as
\begin{subequations}\label{eq:naive_divergence}
\begin{align}
\tilde{\boldsymbol{u}}_i^{(0)\dagger}(r)^* \bcdot \tilde{\boldsymbol{u}}_j^{(0)}(r) &\sim |r - r_c|^{d_a^* + d_b - 3} \sim |r - r_c|^{-2}, \label{eq:naive_div_a} \\
\tilde{\boldsymbol{u}}_i^{(0)\dagger}(r)^* \bcdot \left(\frac{1}{\Rey}\nabla_{m\kappa}^2\tilde{\boldsymbol{u}}_j^{(0)}(r)\right) &\sim \Rey^{-1}|r - r_c|^{d_a^* + d_b - 5} \sim \Rey^{-1}|r - r_c|^{-4}, \label{eq:naive_div_b}
\end{align}
\end{subequations}
where the trailing exponents hold for $J_q \ge \frac{1}{4}$ ($\Real\,d_\pm = \frac{1}{2}$, and the dominant $d_- < \frac{1}{2}$ branch is even more singular when $0 < J_q < \frac{1}{4}$), rendering both integrals non-integrable on $(0, \infty)$.

Physical regularisation across the diffusive critical-layer thickness $|r - r_c| \sim \delta = (|\Phi_c'|\Rey)^{-1/3}$ resolves both obstacles simultaneously. Examining the integral ratio implied by (\ref{eq:naive_divergence}) when the singularity is smoothed at scale $\delta$, integrating $|r - r_c|^{d_a^* + d_b - 3}$ down to $\delta$ gives an overlap scale $\mathcal{S}_\delta(r_c) \sim \delta^{d_a^* + d_b - 2}$, whereas integrating $\Rey^{-1}|r - r_c|^{d_a^* + d_b - 5}$ gives $\Rey^{-1}\delta^{d_a^* + d_b - 4} = \mathcal{S}_\delta(r_c)(\Rey\delta^2)^{-1}$. Their ratio cancels the singular Frobenius exponents completely in all Richardson-number regimes and replaces the smooth-wave $\Rey^{-1}$ factor of Lemma~\ref{lem:nondeg_kelvin} with $(\Rey\delta^2)^{-1} = |\Phi_c'(r_c)|^{2/3}\Rey^{-1/3}$. Replacing the uncoupled inviscid states $\{|\Phi_1^{(0)}\rangle, |\Phi_2^{(0)}\rangle\}$ and their duals $\{\langle \tilde{\Phi}_1^{(0)}|, \langle \tilde{\Phi}_2^{(0)}|\}$ across $|r - r_c| \sim \delta$ by their viscously regularised inner-layer solutions $\{|\Phi_1^\delta\rangle, |\Phi_2^\delta\rangle\}$ and $\{\langle \tilde{\Phi}_1^\delta|, \langle \tilde{\Phi}_2^\delta|\}$ from Theorem~\ref{thm:koppel_matching} allows momentum to diffuse across $r = r_c$. This diffusive coupling connects the inner-core and exterior states through a $2 \times 2$ secular problem, establishing our second main result.

\begin{theorem}[Biorthogonal $2 \times 2$ degenerate secular bifurcation of $\sigma_{c,\pm}^\nu$]\label{thm:secular_2x2}
Let $r_c \in (0, \infty)$ be any simple resonant radius with $\sigma_c^{(0)}(r_c) = -\rmi\omega_c(r_c)$, $\Phi_c' = \rmd\omega_c/\rmd r|_{r_c} \neq 0$ and $\delta = (|\Phi_c'|\Rey)^{-1/3}$. Projecting $(\mathcal{L}_{m\kappa}^\nu - \sigma)|\Phi^\nu\rangle = \boldsymbol{0}$ onto the viscously regularised critical-layer basis $\{|\Phi_1^\delta\rangle, |\Phi_2^\delta\rangle\}$ against $\{\langle \tilde{\Phi}_1^\delta|, \langle \tilde{\Phi}_2^\delta|\}$ reduces as $\Rey \to \infty$ to a dimensionless $2 \times 2$ secular problem $\det[\widehat{\mathsfbi{W}}(r_c) - \Lambda\mathsfbi{I}_2] = 0$ with discriminant
\begin{equation}\label{eq:secular_disc}
\Delta_{\mathrm{sec}}(r_c) \equiv \left(\tr\widehat{\mathsfbi{W}}(r_c)\right)^2 - 4\det\widehat{\mathsfbi{W}}(r_c) = \Big(\widehat{W}_{11}(r_c) - \widehat{W}_{22}(r_c)\Big)^2 + 4\widehat{W}_{12}(r_c)\widehat{W}_{21}(r_c).
\end{equation}
Whenever $\Delta_{\mathrm{sec}}(r_c) \neq 0$, the single inviscid eigenvalue $\sigma_c^{(0)}(r_c) = -\rmi\omega_c(r_c)$ splits into two damped viscous critical-layer branches ($\Real\,\Lambda_\pm(r_c) < 0$) given by
\begin{subequations}\label{eq:secular_roots}
\begin{align}
\sigma_{c,\pm}^\nu(r_c; \Rey) &= -\rmi\omega_c(r_c) + |\Phi_c'(r_c)|^{2/3}\Rey^{-1/3}\Lambda_\pm(r_c) + O(\Rey^{-2/3}), \label{eq:sec_root_a} \\
\Lambda_\pm(r_c) &= \frac{1}{2}\tr\widehat{\mathsfbi{W}}(r_c) \pm \frac{1}{2}\sqrt{\Delta_{\mathrm{sec}}(r_c)}, \label{eq:sec_root_b} \\
\sigma_{c,+}^\nu(r_c; \Rey) - \sigma_{c,-}^\nu(r_c; \Rey) &= |\Phi_c'(r_c)|^{2/3}\Rey^{-1/3}\sqrt{\Delta_{\mathrm{sec}}(r_c)} + O(\Rey^{-2/3}). \label{eq:sec_root_c}
\end{align}
\end{subequations}
\end{theorem}

\begin{proof}
Substituting $|\Phi^\nu\rangle = c_1|\Phi_1^\delta\rangle + c_2|\Phi_2^\delta\rangle$ into $(\mathcal{L}_{m\kappa}^\nu - \sigma)|\Phi^\nu\rangle = \boldsymbol{0}$ and contracting on the left with $\langle \tilde{\Phi}_1^\delta|$ and $\langle \tilde{\Phi}_2^\delta|$ yields $[\mathsfbi{M} - (\sigma - \sigma_c^{(0)})\mathsfbi{G}]\boldsymbol{c} = \boldsymbol{0}$. A non-zero disturbance requires
\begin{equation}\label{eq:gen_secular}
\det\!\Big[\mathsfbi{M}(r_c; \Rey) - \big(\sigma - \sigma_c^{(0)}(r_c)\big)\mathsfbi{G}(r_c; \Rey)\Big] = 0,
\end{equation}
with $2 \times 2$ regularised overlap and operator-shift matrices ($i, j \in \{1, 2\}$)
\begin{equation}\label{eq:gm_defs}
G_{ij}(r_c; \Rey) \equiv \langle \tilde{\Phi}_i^\delta | \Phi_j^\delta \rangle, \qquad M_{ij}(r_c; \Rey) \equiv \left\langle \tilde{\Phi}_i^\delta \;\middle|\; \left(\mathcal{L}_{m\kappa}^0 - \sigma_c^{(0)}(r_c)\right) + \frac{1}{\Rey}\nabla_{m\kappa}^2 \;\middle|\; \Phi_j^\delta \right\rangle.
\end{equation}
Outside the inner critical layer, $|\Phi_j^\delta\rangle$ reduces to $|\Phi_j^{(0)}\rangle$, which satisfies $(\mathcal{L}_{m\kappa}^0 - \sigma_c^{(0)})|\Phi_j^{(0)}\rangle = \boldsymbol{0}$, and matched-asymptotic overlap splitting \citep{maslowe1986critical, bender1999advanced} confirms that outer tails of (\ref{eq:naive_divergence}) are subdominant to $|r - r_c| \lesssim \delta$. Changing variables to $\eta = (r - r_c)/\delta$ ($\rmd r = \delta\,\rmd\eta$) factors out the common singular overlap scale $\mathcal{S}_\delta(r_c)$ ($\delta^{-1}$ for $J_q > \frac{1}{4}$, $\delta^{-1}\ln\delta^{-1}$ for $J_q = \frac{1}{4}$ and $\delta^{2d_- - 2}$ for $0 < J_q < \frac{1}{4}$). Inside the layer, local Doppler detuning $-\rmi[\omega_c(r_c + \delta\eta) - \omega_c(r_c)] = -\rmi\,\sgn(\Phi_c')|\Phi_c'|^{2/3}\Rey^{-1/3}\eta + O(\delta^2)$ and radial diffusion $(\Rey\delta^2)^{-1}\partial_\eta^2 = |\Phi_c'|^{2/3}\Rey^{-1/3}\partial_\eta^2$ both contain the prefactor $|\Phi_c'(r_c)|^{2/3}\Rey^{-1/3}$, whereas $-\Rey^{-1}k_{\mathrm{eff}}^2(r_c)$ is smaller by $O(\delta^2)$. Integrating $\partial_\eta^2$ by parts once expands (\ref{eq:gm_defs}) as
\begin{subequations}\label{eq:gm_asymp}
\begin{align}
\mathsfbi{G}(r_c; \Rey) &= \mathcal{S}_\delta(r_c)\Big[\widehat{\mathsfbi{G}}(r_c) + O(\delta)\Big], \label{eq:gm_asymp_a} \\
\mathsfbi{M}(r_c; \Rey) &= \mathcal{S}_\delta(r_c)\,|\Phi_c'(r_c)|^{2/3}\Rey^{-1/3}\Big[\widehat{\mathsfbi{M}}(r_c) + O(\delta)\Big], \label{eq:gm_asymp_b}
\end{align}
\end{subequations}
where $\widehat{\mathsfbi{G}}(r_c)$ and $\widehat{\mathsfbi{M}}(r_c) = \widehat{\mathsfbi{M}}^{\mathrm{adv}}(r_c) + \widehat{\mathsfbi{M}}^{\mathrm{visc}}(r_c)$ are $O(1)$ dimensionless inner-layer integrals over the stretched tangential profiles $(\bar{v}_j, \bar{w}_j)$ and duals $(\widetilde{V}_i, \widetilde{W}_i)$, with $\widehat{M}_{ij}^{\mathrm{visc}} = -r_c\int_{-\infty}^\infty (\partial_\eta\widetilde{V}_i^*\partial_\eta\bar{v}_j + \partial_\eta\widetilde{W}_i^*\partial_\eta\bar{w}_j)\,\rmd\eta$. Dividing (\ref{eq:gen_secular}) by $\mathcal{S}_\delta(r_c)|\Phi_c'|^{2/3}\Rey^{-1/3} \neq 0$ and setting $\widehat{\mathsfbi{W}}(r_c) \equiv [\widehat{\mathsfbi{G}}(r_c)]^{-1}\widehat{\mathsfbi{M}}(r_c)$ reduces the determinant to the $2 \times 2$ quadratic $\det[\widehat{\mathsfbi{W}}(r_c) - \Lambda\mathsfbi{I}_2 + O(\delta)] = 0$ with discriminant (\ref{eq:secular_disc}), whose roots give (\ref{eq:secular_roots}).
\end{proof}

Theorem~\ref{thm:secular_2x2} makes the physical mechanism of the two-branch splitting transparent. In a symmetric planar shear configuration with mirror-image domains across $r_c$, one could obtain $\widehat{W}_{11} = \widehat{W}_{22}$. In a cylindrical vortex, however, the inner-core state $|\Phi_1^\delta\rangle$ resides on the bounded curved core $(0, r_c)$ constrained by the vortex axis $r = 0$ ($\eta < 0$), whereas the exterior state $|\Phi_2^\delta\rangle$ resides on the unbounded outer domain $(r_c, \infty)$ decaying to ambient rest as $r \to \infty$ ($\eta > 0$). Because these two states enter the diffusive layer from inner and outer radial regions with unequal Frobenius weights and opposite Stokes-sector phases, their diagonal self-damping elements differ ($\widehat{W}_{11} \neq \widehat{W}_{22}$) while viscous diffusion across $|\eta| \lesssim 2$ generates non-zero off-diagonal inner--outer coupling ($\widehat{W}_{12}, \widehat{W}_{21} \neq 0$). Consequently, $\Delta_{\mathrm{sec}}(r_c) \neq 0$, lifting the two-fold inviscid degeneracy into an inner-skewed, less-damped right branch ($\sigma_{c,+}^\nu$) and an outer-skewed, more-damped left branch ($\sigma_{c,-}^\nu$), while positive-definiteness of $-\widehat{\mathsfbi{M}}^{\mathrm{visc}}$ shifts both branches strictly into the damped left half-plane ($\Real\,\Lambda_\pm < 0$).

\section{Quantitative corroboration via mapped Legendre spectral computations}\label{sec:numerical}

\subsection{Numerical implementation upon \texttt{MLegS} and benchmark configurations}\label{sec:mlegs_setup}

To test Theorems~\ref{thm:no_2d_spectrum}, \ref{thm:koppel_matching} and \ref{thm:secular_2x2} alongside Lemma~\ref{lem:nondeg_kelvin} quantitatively, we solve the toroidal--poloidal eigenvalue problem (\ref{eq:tp_evp}) using the mapped associated Legendre spectral collocation method built upon the open-source Modern Fortran package \texttt{MLegS} \citep{lee2026mlegs}. Expanding $\tilde{\psi}(r)$ and $\tilde{\chi}(r)$ in $M$ mapped basis functions $P_{L_n}^{|m|}(r) \equiv P_n^{|m|}((r^2 - L^2)/(r^2 + L^2))$ ($n = |m|, \dots, |m| + M - 1$; map scale $L > 0$) collocated at $N = M + 2$ Gauss--Legendre radial nodes $r_j(L) = L\sqrt{(1 + \zeta_j)/(1 - \zeta_j)} \in (0, \infty)$ ($\zeta_j \in (-1, 1)$) enforces exact pole regularity at $r = 0$ and far-field decay as $r \to \infty$ without radial truncation, yielding a standard $2M \times 2M$ matrix problem $(\mathsfbi{L}_{m\kappa}^\nu - \sigma\mathsfbi{I}_{2M})\tilde{\boldsymbol{\varrho}} = \boldsymbol{0}$ with $\mathsfbi{L}_{m\kappa}^\nu = \mathsfbi{L}_{m\kappa}^0 + \Rey^{-1}\mathsfbi{H}$.

Preliminary verification checks confirm spectral accuracy prior to critical-layer diagnostics. At $M = 200$, quadrature orthonormality, exact five-band Laplacian evaluation and three-dimensional toroidal--poloidal forward and inverse transforms hold within $3.4 \times 10^{-12}$, while discrete inviscid and viscous $q$-vortex eigenvalues reproduce \citet{fabre2006kelvin} and \citet[table~1]{lee2023linear} to more than $8$ significant digits. Spectral maps, $41 \times 41$ pseudospectral grids, $21$-point map-parameter ($L$) scans, eigenfunction profiles and discrete Kelvin perturbation benchmarks were computed at $M = 400$ ($2M = 800$), whereas four-decade critical-layer perturbation scalings across $\Rey \in [10^3, 10^6]$ were performed at $M = 750$ ($2M = 1500$, cross-checked against $M = 800$ data from \citealp{lee2023linear}) so that the thin $O(\Rey^{-1/3})$ diffusive layer remains resolved up to $\Rey = 10^6$. Following \citet{lee2023linear}, two representative high-swirl configurations with wavenumbers of order unity are examined: the pure-swirl Lamb--Oseen vortex with $(m, \kappa, q) = (1, 1.0, \infty)$ and the axial-flow Batchelor vortex with $(m, \kappa, q) = (2, 3.0, 4.0)$.

\subsection{Pseudospectral regions versus continuous critical-layer loci under map-parameter variation}\label{sec:num_pseudoloci}

\begin{figure}
\centering
\includegraphics[width=0.94\textwidth]{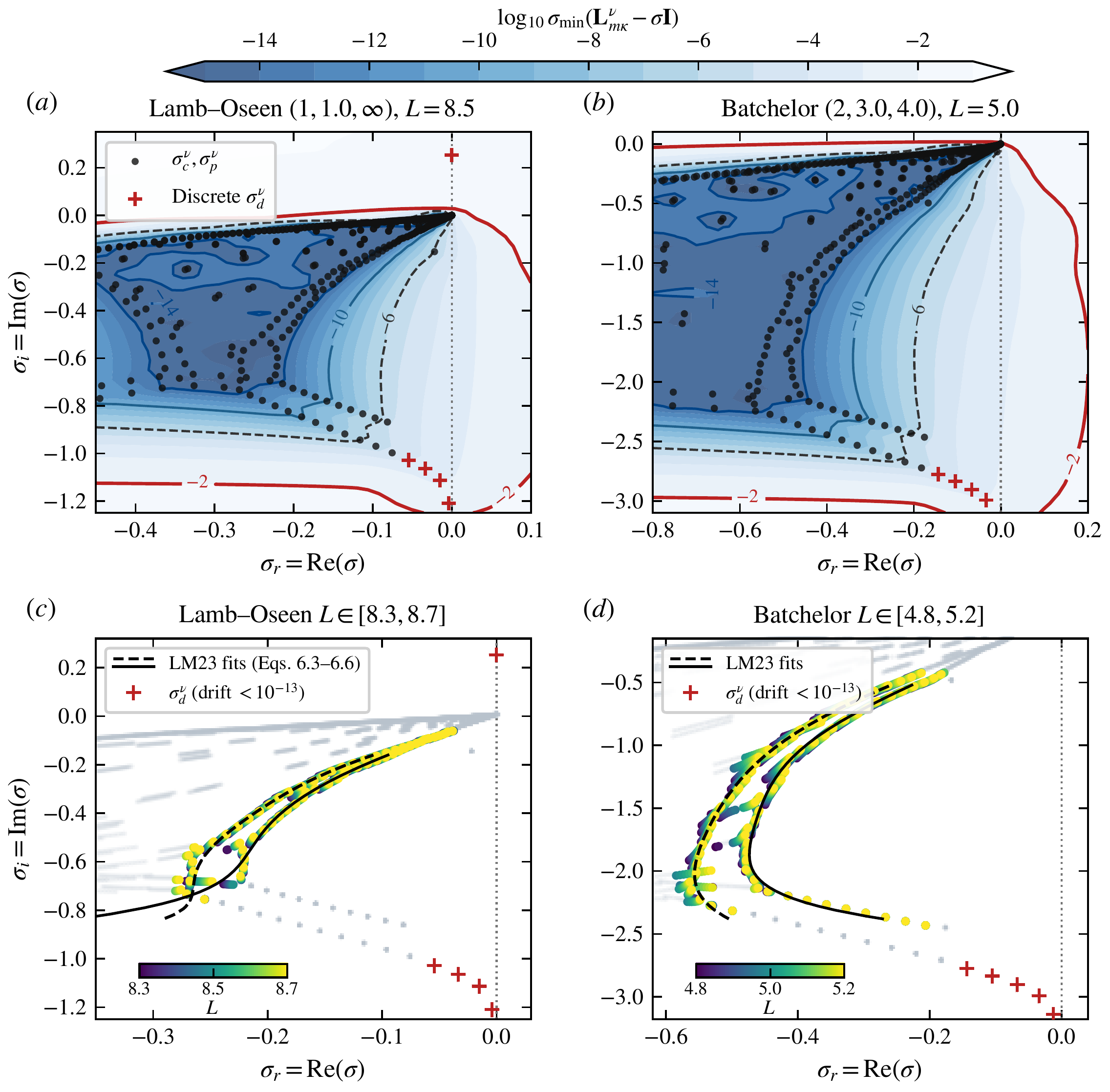}
\caption{Pseudospectral minimum singular-value contours $\log_{10}\sigma_{\min}(\mathsfbi{L}_{m\kappa}^\nu - \sigma\mathsfbi{I})$ and $21$-point map-parameter ($L$) eigenvalue overlays at $\Rey = 10^4$ ($M = 400$). (\textit{a},\,\textit{b}) Filled $\varepsilon$-pseudospectral contours ($\log_{10}\sigma_{\min} \in \{-14, -10, -6, -2\}$) and single-$L$ eigenvalues ($\sigma_c^\nu, \sigma_p^\nu$ dots and discrete Kelvin $\sigma_d^\nu$ crosses) for (\textit{a}) the Lamb--Oseen vortex $(1, 1.0, \infty)$ at $L = 8.5$ and (\textit{b}) the Batchelor vortex $(2, 3.0, 4.0)$ at $L = 5.0$. (\textit{c},\,\textit{d}) Superimposed spectra collected across $21$ map parameters (\textit{c}) $L \in [8.3, 8.7]$ for the Lamb--Oseen vortex and (\textit{d}) $L \in [4.8, 5.2]$ for the Batchelor vortex (colour-coded by $L$ along $\sigma_{c,\pm}^\nu$), compared against the sixth-degree polynomial loci of \citet[equations~(6.3)--(6.6)]{lee2023linear} (dashed for $\sigma_{c,-}^\nu$ and solid for $\sigma_{c,+}^\nu$).}
\label{fig:pseudoloci}
\end{figure}

Figure~\ref{fig:pseudoloci} tests the distinction between $\sigma_p^\nu$ and $\sigma_{c,\pm}^\nu$ predicted by Theorems~\ref{thm:no_2d_spectrum} and \ref{thm:koppel_matching} together with the map-parameter ($L$) resolution analysis in \S\,\ref{sec:koppel} at $\Rey = 10^4$. Evaluating the minimum singular value $\sigma_{\min}(\mathsfbi{L}_{m\kappa}^\nu - \sigma\mathsfbi{I}) = \|(\mathsfbi{L}_{m\kappa}^\nu - \sigma\mathsfbi{I})^{-1}\|_2^{-1}$ via unitary Schur factorisation and overflow-scaled triangular inverse iteration (verified against singular value decomposition within $10^{-10}$) reveals a deep two-dimensional $\varepsilon$-pseudospectral region across $\sigma_p^\nu$ in figures~\ref{fig:pseudoloci}\textit{a} and \ref{fig:pseudoloci}\textit{b}. Inside $\Real\,\sigma < -0.05$, $\sigma_{\min}$ decreases to $1.15 \times 10^{-16}$ ($\log_{10}\sigma_{\min} = -15.94$) for the Lamb--Oseen vortex ($L = 8.5$) and $7.76 \times 10^{-17}$ ($\log_{10}\sigma_{\min} = -16.11$) for the Batchelor vortex ($L = 5.0$), attaining the double-precision roundoff limit ($\varepsilon_{\mathrm{mach}} \approx 2.22 \times 10^{-16}$). Directly confirming Theorem~\ref{thm:no_2d_spectrum}(ii), double-precision roundoff perturbations are large enough to populate this entire two-dimensional pseudospectral region with scattered matrix eigenvalues even though no area of exact eigenvalues exists. At $\varepsilon = 10^{-2}$ ($\log_{10}\sigma_{\min} = -2$), the contour bulges across the imaginary axis into $\Real\,\sigma > 0$, explaining physically why transient disturbances in a linearly stable vortex can still amplify substantially over finite times \citep{trefethen2005spectra, mao2012transient, lee2025transient}.

Figures~\ref{fig:pseudoloci}\textit{c} and \ref{fig:pseudoloci}\textit{d} overlay discrete eigenvalues computed across $21$ slightly shifted map scales ($L \in [8.3, 8.7]$ and $L \in [4.8, 5.2]$). Consistent with the collocation-resolution analysis in \S\,\ref{sec:koppel}, smooth discrete Kelvin waves outside the critical-layer frequency range remain converged to machine precision (varying by at most $4.00 \times 10^{-15}$ around $-0.00400044 - 1.20982938\rmi$ in figure~\ref{fig:pseudoloci}\textit{c} and $2.00 \times 10^{-14}$ around $-0.01232488 - 3.14131447\rmi$ in figure~\ref{fig:pseudoloci}\textit{d}). Deep inside $\sigma_p^\nu$, wavepacket pseudomodes scatter irregularly without forming curves. Near the least-damped boundary of $\sigma_p^\nu$, however, the resolved critical-layer eigenvalues trace two continuous curves $\sigma_{c,-}^\nu$ and $\sigma_{c,+}^\nu$ as $r_{c,j}(L) \propto L$ varies with $L$. Comparing these scanned curves against the sixth-degree polynomial fits of \citet[equations~(6.3)--(6.6)]{lee2023linear} yields root-mean-square real-part differences of $(3.68\text{--}3.86) \times 10^{-3}$ for the Lamb--Oseen vortex and $(4.67\text{--}6.48) \times 10^{-3}$ for the Batchelor vortex.

\subsection{Spatial inheritance of outer inviscid profiles across the viscous layer}\label{sec:num_profiles}

\begin{figure}
\centering
\includegraphics[width=0.94\textwidth]{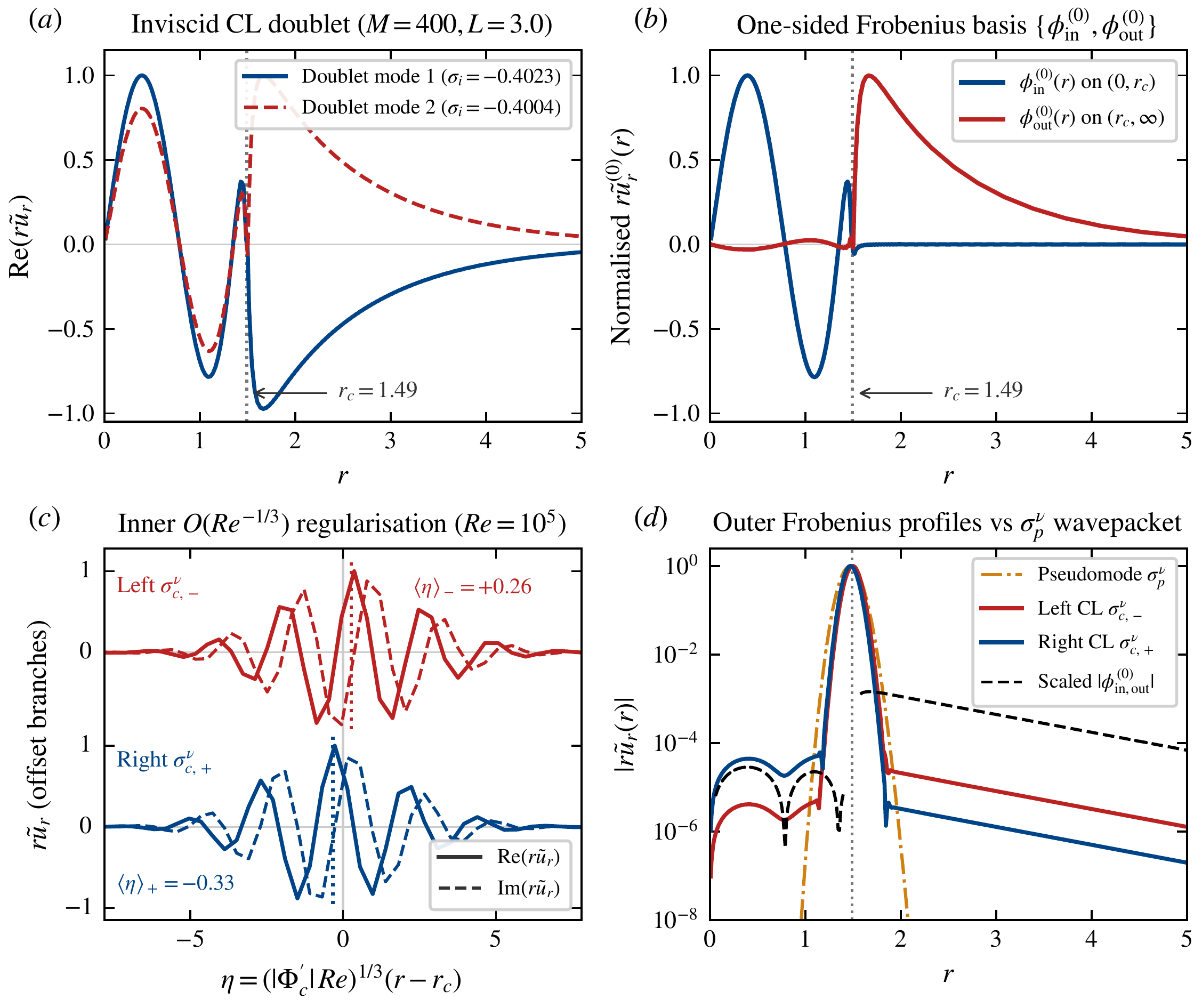}
\caption{Spatial radial-flux eigenfunctions $r\tilde{u}_r(r)$ of the Lamb--Oseen vortex $(1, 1.0, \infty)$ near $r_c \approx 1.49$ illustrating two-fold inviscid critical-layer degeneracy and viscous $O(\Rey^{-1/3})$ regularisation ($M = 400$). (\textit{a}) Computed inviscid critical-layer doublet $\Real(r\tilde{u}_r)$ at $L = 3.0$ ($\sigma_i = -0.4023$ and $-0.4004$). (\textit{b}) Linear decomposition into the one-sided inner-core and exterior basis $\{\phi_{\mathrm{in}}^{(0)}, \phi_{\mathrm{out}}^{(0)}\}$ supported on $(0, r_c)$ and $(r_c, \infty)$, respectively. (\textit{c}) Vertically offset viscous left-branch ($\sigma_{c,-}^\nu$) and right-branch ($\sigma_{c,+}^\nu$) profiles $\Real(r\tilde{u}_r)$ (solid) and $\Imag(r\tilde{u}_r)$ (dashed) at $\Rey = 10^5$ ($L = 2.0$) versus stretched inner coordinate $\eta = (|\Phi_c'|\Rey)^{1/3}(r - r_c)$, showing opposite-signed energy centroids $\langle\eta\rangle_- = +0.26$ and $\langle\eta\rangle_+ = -0.33$. (\textit{d}) Semi-logarithmic amplitude $|r\tilde{u}_r(r)|$ comparing $\sigma_{c,\pm}^\nu$ against the scaled outer inviscid profiles $|\phi_{\mathrm{in},\mathrm{out}}^{(0)}|$ and a localised potential wavepacket pseudomode $\sigma_p^\nu$.}
\label{fig:profiles}
\end{figure}

Figure~\ref{fig:profiles} visualises the spatial flow structure behind Lemma~\ref{lem:frobenius} and Theorem~\ref{thm:koppel_matching}(ii). In the inviscid Lamb--Oseen solve at $L = 3.0$ ($M = 400$), all eigenvalues lie on the imaginary axis within $6.8 \times 10^{-15}$, and critical-layer disturbances emerge in tight frequency doublets such as $\sigma^{(0)} = -0.402310\rmi$ and $-0.400395\rmi$ ($\Delta\sigma_i = 1.92 \times 10^{-3}$ at $r_c = 1.4904$) depicted in figure~\ref{fig:profiles}\textit{a}. Taking the two linear combinations of these computed eigenvectors that vanish at $1.5r_c$ and $0.5r_c$, respectively, cleanly separates the inner-core mode $\phi_{\mathrm{in}}^{(0)}$ supported on $(0, r_c)$ from the exterior mode $\phi_{\mathrm{out}}^{(0)}$ supported on $(r_c, \infty)$ in figure~\ref{fig:profiles}\textit{b}, confirming Lemma~\ref{lem:frobenius}(ii).

Restoring viscosity at $\Rey = 10^5$ splits this doublet into left- and right-branch modes at $\sigma_{c,-}^\nu = -0.09230 - 0.40247\rmi$ ($r_c = 1.4876$) and $\sigma_{c,+}^\nu = -0.08589 - 0.40466\rmi$ ($r_c = 1.4820$) for the Lamb--Oseen vortex ($L = 2.0$, $M = 400$), and similarly at $\sigma_{c,-}^\nu = -0.16866 - 0.87162\rmi$ and $\sigma_{c,+}^\nu = -0.15909 - 0.88047\rmi$ for the Batchelor vortex ($L = 2.5$, $M = 400$). Plotting the radial flux against the stretched inner variable $\eta = (|\Phi_c'|\Rey)^{1/3}(r - r_c)$ ($\delta = 0.0294$ in figure~\ref{fig:profiles}\textit{c}) maps the inner oscillations onto a $\Rey$-invariant dimensionless width $\sigma_\eta \approx 1.59\text{--}1.64$. The two branches exhibit opposite radial skew, with the more-damped left branch shifted outward ($\langle \eta \rangle_- = +0.26 > 0$) and the less-damped right branch shifted inward toward the core ($\langle \eta \rangle_+ = -0.33 < 0$). For experimentalists and receptivity modelling, the semi-logarithmic plot in figure~\ref{fig:profiles}\textit{d} highlights the key spatial contrast with $\sigma_p^\nu$. Whereas a potential wavepacket pseudomode decays rapidly like a Gaussian away from its turning radius, both viscous critical-layer modes transition outside $|\eta| \lesssim 5$ onto smooth global outer profiles matching $|\phi_{\mathrm{in}}^{(0)}|$ and $|\phi_{\mathrm{out}}^{(0)}|$ at relative amplitude $O(10^{-6}\text{--}10^{-5})$, consistent with the inner-layer WKBJ attenuation factor $\exp(-\frac{2}{3}|\Real\,\Lambda_\pm|^{3/2}) \in [3.0 \times 10^{-7}, 1.6 \times 10^{-6}]$ of Theorem~\ref{thm:koppel_matching}(ii).

\subsection{Regular $O(\Rey^{-1})$ Kelvin shifts versus $O(\Rey^{-1/3})$ secular critical-layer bifurcation}\label{sec:num_perturbation}

\begin{table}
  \begin{center}
  \def~{\hphantom{0}}
  \setlength{\tabcolsep}{3.0pt}
  \begin{tabular}{lccc}
      Quantity & Lamb--Oseen & Batchelor & Ratio \\
      $(m, \kappa, q)$ & $(1, 1.0, \infty)$ & $(2, 3.0, 4.0)$ & (Bat.\,/\,LO) \\[3pt]
      Inviscid frequency $\sigma_c^{(0)}$ & $-0.4030\rmi$ & $-0.8840\rmi$ & $2.194$ \\
      Critical radius $r_c$ & $1.4862$ & $1.4905$ & $1.003$ \\
      Wavenumber factor $k_{\mathrm{eff}}^2(r_c)$ & $1.4527$ & $10.8006$ & $7.435$ \\
      Shear prefactor $|\Phi_c'(r_c)|^{2/3}$ & $0.5379$ & $1.0189$ & $1.894$ \\[3pt]
      Midpoint $|\bar{\sigma}_{r,c}^\nu|$ ($\Rey = 10^5$) & $0.08912$ & $0.16359$ & $1.836$ \\
      Branches $(\sigma_{r,-}, \sigma_{r,+})$ ($\Rey = 10^5$) & $(-0.09233, -0.08590)$ & $(-0.16840, -0.15878)$ & $(1.824, 1.848)$ \\
      Secular roots $(\Real\,\Lambda_-, \Real\,\Lambda_+)$ & $(-7.973, -7.394)$ & $(-7.750, -7.256)$ & $(0.972, 0.981)$ \\
      Secular $O(\Rey^{-1/3})$ ($\Rey = 10^4$) & $(-0.1991, -0.1846)$ & $(-0.3665, -0.3431)$ & $(1.841, 1.859)$ \\
      Poly.\ fit $(\sigma_{r,-}, \sigma_{r,+})$ ($\Rey = 10^4$) & $(-0.2126, -0.1890)$ & $(-0.3978, -0.3576)$ & $(1.871, 1.892)$ \\
      Unreg.\ $2 \times 2$ midpoint ($\Rey = 10^4$) & $-5.383$ & $-8.253$ & $1.533$ \\
      Log--log slopes ($\Rey = 10^3\text{--}10^6$) & $(-0.356, -0.323)$ & $(-0.370, -0.352)$ & -- \\
  \end{tabular}
  \caption{Cross-vortex comparison (including Batchelor-to-Lamb--Oseen magnitude ratios) of $k_{\mathrm{eff}}^2(r_c) = \kappa^2 + m^2/r_c^2$, Doppler-shear prefactor $|\Phi_c'(r_c)|^{2/3}$ and regularised $2 \times 2$ secular bifurcation predictions (\ref{eq:secular_roots}) ($M = 750$; theoretical log--log slope $-\frac{1}{3} \approx -0.333$) against the unregularised inviscid $2 \times 2$ ($\propto \Rey^{-1}$) midpoint and the $\Rey = 10^4$ polynomial fits of \citet[\S\,6.4.2]{lee2023linear}. Auxiliary Frobenius and inner-scale parameters are listed in table~\ref{tab:app_frob}.}
  \label{tab:cl_params}
  \end{center}
\end{table}

\begin{table}
  \begin{center}
  \def~{\hphantom{0}}
  \setlength{\tabcolsep}{3.1pt}
  \begin{tabular}{llcccccc}
      Vortex & Mode & $\sigma^{(0)}$ & $\Delta\omega_{\mathrm{edge}}$ & $\sigma_d^{(1)}$ & $\kappa_{\mathrm{b}}$ & $|\Delta\sigma_{\mathrm{err}}|_{10^6}$ & $R_{10^4:10^6}$ \\[3pt]
      Lamb--Oseen & Counter.\ 1 & $+0.2527134\rmi$ & $0.2527$ & ~~$-2.1404$ & ~$1.33$ & $4.14 \times 10^{-12}$ & $1.00 \times 10^4$ \\
      $(1, 1.0, \infty)$ & Cograde 1 & $-1.2099274\rmi$ & $0.2099$ & ~$-40.0852$ & ~$6.75$ & $9.91 \times 10^{-9~}$ & $0.99 \times 10^4$ \\
      $L = 3.5$ & Cograde 2 & $-1.1152222\rmi$ & $0.1152$ & $-157.8618$ & $19.32$ & $2.17 \times 10^{-7~}$ & $0.88 \times 10^4$ \\
       & Cograde 3 & $-1.0735337\rmi$ & $0.0735$ & $-414.4568$ & $41.88$ & $2.08 \times 10^{-6~}$ & $0.58 \times 10^4$ \\
       & Crit.\ layer & $-0.4030000\rmi$ & $0$ & diverges & $\infty$ & \multicolumn{2}{c}{$O(\Rey^{-1/3})$ secular (table~\ref{tab:cl_params})} \\[4pt]
      Batchelor & Cograde 1 & $-3.1417067\rmi$ & $0.3917$ & $-123.6904$ & ~$9.41$ & $4.00 \times 10^{-8~}$ & $0.99 \times 10^4$ \\
      $(2, 3.0, 4.0)$ & Cograde 2 & $-2.9967869\rmi$ & $0.2468$ & $-355.5609$ & $23.19$ & $4.87 \times 10^{-7~}$ & $0.88 \times 10^4$ \\
      $L = 2.5$ & Cograde 3 & $-2.9198290\rmi$ & $0.1698$ & $-800.6523$ & $45.86$ & $3.33 \times 10^{-6~}$ & $0.64 \times 10^4$ \\
       & Crit.\ layer & $-0.8840000\rmi$ & $0$ & diverges & $\infty$ & \multicolumn{2}{c}{$O(\Rey^{-1/3})$ secular (table~\ref{tab:cl_params})} \\
  \end{tabular}
  \caption{Comparative progression of first-order non-degenerate biorthogonal Kelvin shifts $\sigma_d^{(1)}$ (\ref{eq:kelvin_shift}) as the frequency gap $\Delta\omega_{\mathrm{edge}} \equiv \mathrm{dist}(\sigma^{(0)}, \sigma_c^0)$ narrows toward $\sigma_c^0$ ($[-\rmi, 0]$ for Lamb--Oseen and $[-2.75\rmi, 0]$ for Batchelor), showing biorthogonal condition numbers $\kappa_{\mathrm{b}} \equiv \|\tilde{\Phi}_d^{(0)}\|\,\|\Phi_d^{(0)}\|/|\langle \tilde{\Phi}_d^{(0)} | \Phi_d^{(0)} \rangle|$, $\Rey = 10^6$ remainders $|\Delta\sigma_{\mathrm{err}}|_{\Rey} \equiv |\sigma_d^\nu(\Rey) - (\sigma_d^{(0)} + \Rey^{-1}\sigma_d^{(1)})|$ and two-decade error ratios $R_{10^4:10^6} \equiv |\Delta\sigma_{\mathrm{err}}|_{10^4}/|\Delta\sigma_{\mathrm{err}}|_{10^6}$ (theoretical $O(\Rey^{-2})$ ratio $1.00 \times 10^4$; full $\Rey = 10^3\text{--}10^6$ data in table~\ref{tab:app_kelvin}).}
  \label{tab:kelvin_shifts}
  \end{center}
\end{table}

\begin{figure}
\centering
\includegraphics[width=0.95\textwidth]{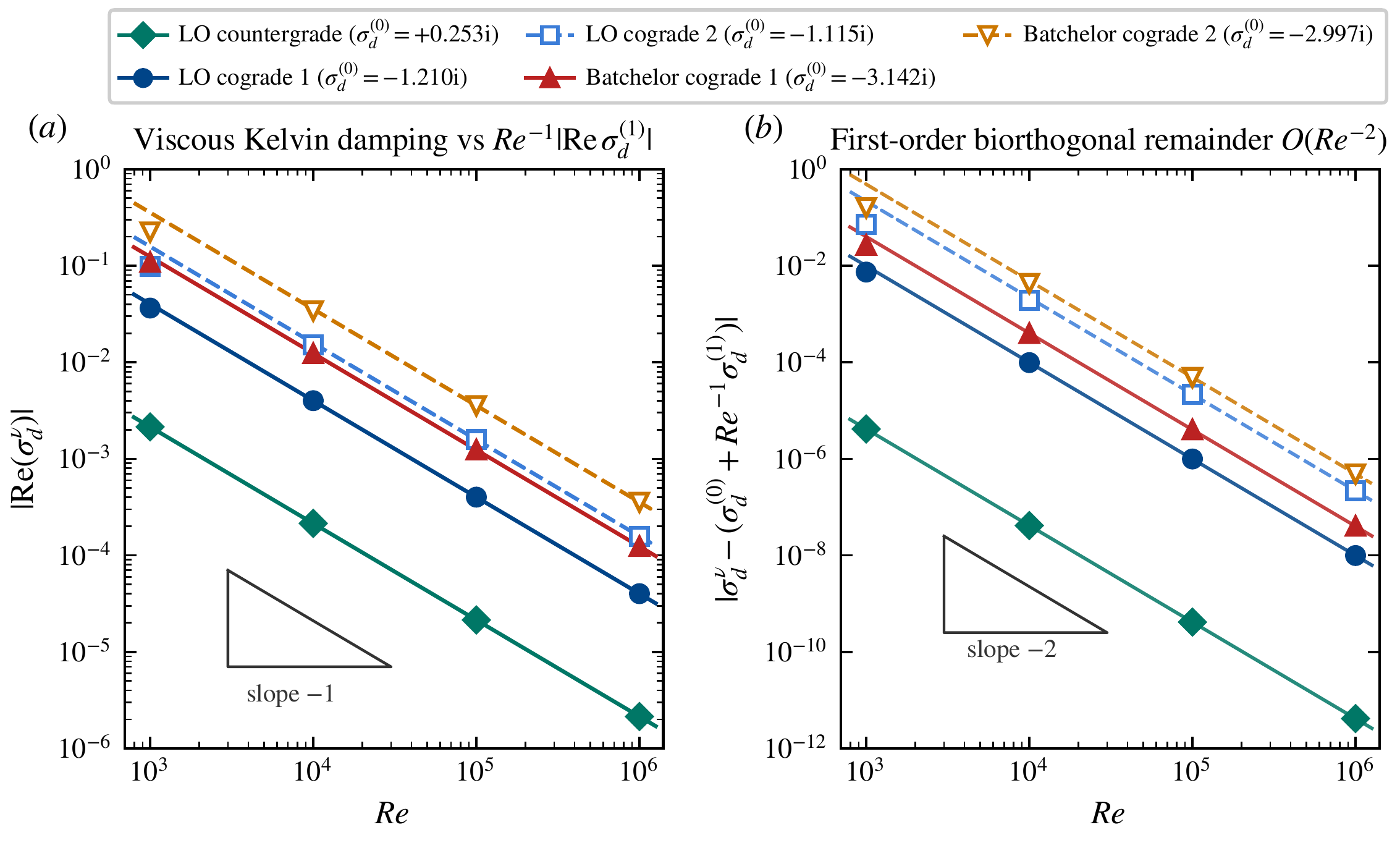}
\caption{Validation of non-degenerate biorthogonal perturbation theory (Lemma~\ref{lem:nondeg_kelvin}) for smooth discrete Kelvin modes across $\Rey = 10^3$ to $10^6$ ($M = 400$). (\textit{a}) Exact viscous damping rates $|\Real(\sigma_d^\nu)|$ compared against the leading-order prediction $\Rey^{-1}|\Real(\sigma_d^{(1)})|$ showing the $-1$ power-law slope for five representative countergrade and cograde Lamb--Oseen and Batchelor Kelvin modes. (\textit{b}) Absolute perturbation remainder $|\sigma_d^\nu(\Rey) - (\sigma_d^{(0)} + \Rey^{-1}\sigma_d^{(1)})|$ confirming the $O(\Rey^{-2})$ asymptotic truncation scaling.}
\label{fig:kelvin}
\end{figure}

\begin{figure}
\centering
\includegraphics[width=0.915\textwidth]{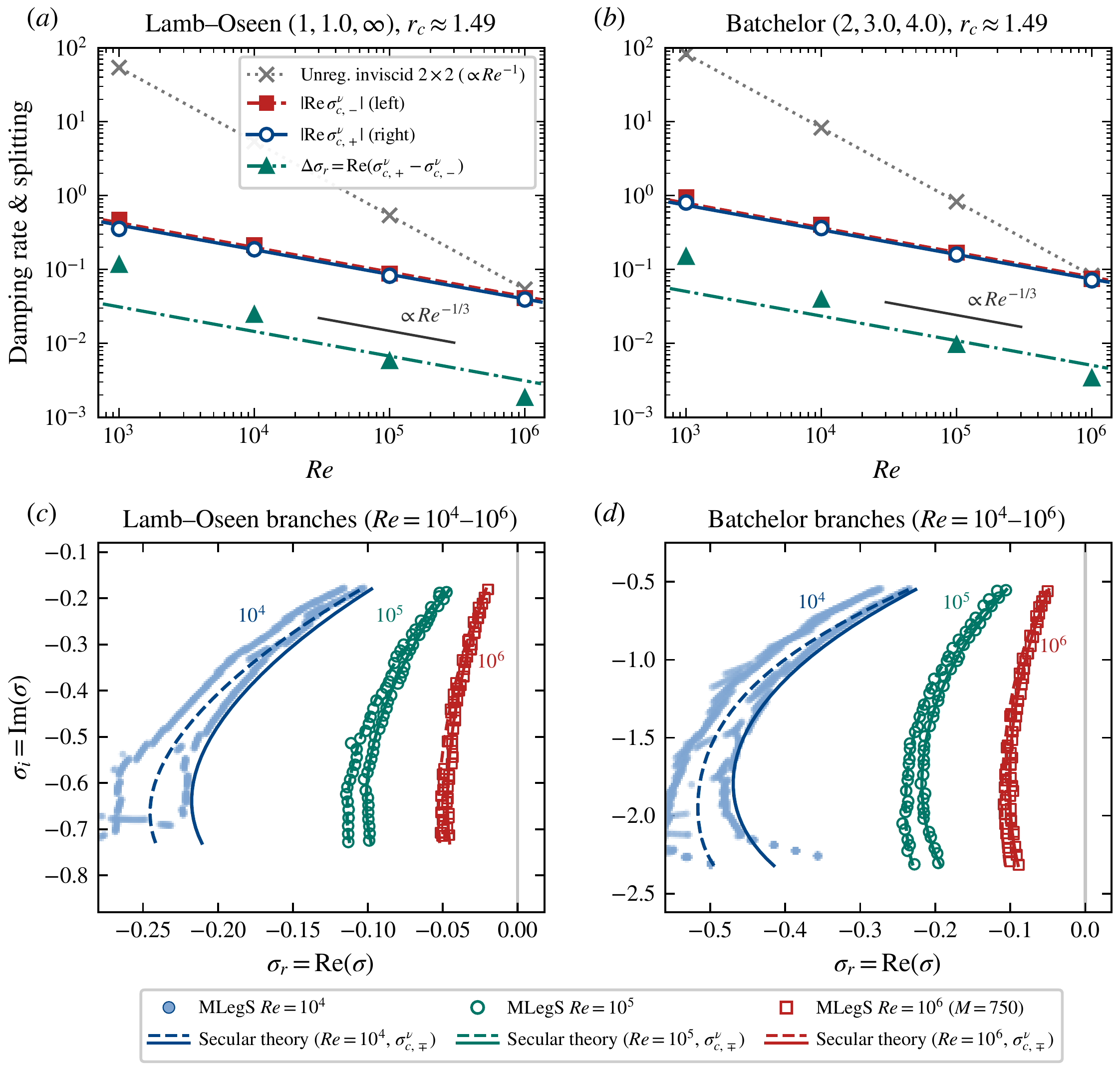}
\caption{Validation of regularised $2 \times 2$ biorthogonal secular perturbation theory (Theorem~\ref{thm:secular_2x2}) across $\Rey = 10^3$ to $10^6$ ($M = 750$). (\textit{a},\,\textit{b}) Log--log scaling of left-branch damping $|\Real\,\sigma_{c,-}^\nu|$, right-branch damping $|\Real\,\sigma_{c,+}^\nu|$ and branch splitting $\Delta\sigma_r = \Real(\sigma_{c,+}^\nu - \sigma_{c,-}^\nu)$ against the leading $O(|\Phi_c'|^{2/3}\Rey^{-1/3})$ secular curves (\ref{eq:secular_roots}) (dashed for $\sigma_{c,-}^\nu$, solid for $\sigma_{c,+}^\nu$ and dash-dotted for $\Delta\sigma_r$) and the unregularised inviscid $2 \times 2$ projection $\Rey^{-1}\mathsfbi{H}^{(0)}$ (dotted grey line with crosses; $\mathsfbi{H}^{(0)}$ is evaluated on the $\Rey$-independent inviscid doublet $\{|\Phi_1^{(0)}\rangle, |\Phi_2^{(0)}\rangle\}$ without $O(\Rey^{-1/3})$ inner smoothing and therefore scales as $\propto \Rey^{-1}$) for (\textit{a}) the Lamb--Oseen vortex $(1, 1.0, \infty)$ near $\sigma_c^{(0)} = -0.403\rmi$ ($r_c \approx 1.49$) and (\textit{b}) the Batchelor vortex $(2, 3.0, 4.0)$ near $\sigma_c^{(0)} = -0.884\rmi$ ($r_c \approx 1.49$). (\textit{c},\,\textit{d}) Complex growth-rate plane comparison across $\Rey = 10^4$, $10^5$ and $10^6$ between \texttt{MLegS}-computed critical-layer eigenvalues (symbols; top legend row) and their leading-order regularised $2 \times 2$ secular predictions (\ref{eq:secular_roots}) (curves, dashed for $\sigma_{c,-}^\nu$ and solid for $\sigma_{c,+}^\nu$; bottom legend row) for (\textit{c}) Lamb--Oseen and (\textit{d}) Batchelor vortices.}
\label{fig:secular}
\end{figure}

Figures~\ref{fig:kelvin} and \ref{fig:secular} together with tables~\ref{tab:cl_params} and \ref{tab:kelvin_shifts} contrast the regular $O(\Rey^{-1})$ damping of smooth Kelvin waves (Lemma~\ref{lem:nondeg_kelvin}) against the singular $O(|\Phi_c'|^{2/3}\Rey^{-1/3})$ degenerate bifurcation of critical-layer modes (Theorem~\ref{thm:secular_2x2}). For all tracked Kelvin waves in table~\ref{tab:kelvin_shifts} and figure~\ref{fig:kelvin}, $\sigma_d^{(1)}$ is real and strictly negative, damping each core wave in direct proportion to $\Rey^{-1}$ with an $O(\Rey^{-2})$ remainder that decreases to $4.14 \times 10^{-12}$ at $\Rey = 10^6$ for the countergrade wave ($R_{10^4:10^6} = 1.00 \times 10^4$). As higher cograde radial overtones approach the edge of $\sigma_c^0$ ($\Delta\omega_{\mathrm{edge}} \to 0^+$ in table~\ref{tab:kelvin_shifts}), radial core oscillations sharpen, $|\sigma_d^{(1)}|$ and $\kappa_{\mathrm{b}}$ climb from $1.33$ to $45.86$, and $R_{10^4:10^6}$ falls to $(0.58\text{--}0.64) \times 10^4$ at $\Rey = 10^4$, signalling the impending breakdown of the regular $O(\Rey^{-1})$ expansion at $\Delta\omega_{\mathrm{edge}} = 0$.

Once $\sigma$ enters $\sigma_c^0$ ($\Delta\omega_{\mathrm{edge}} = 0$), applying unregularised degenerate perturbation theory directly to the inviscid critical-layer doublet $\{|\Phi_1^{(0)}\rangle, |\Phi_2^{(0)}\rangle\}$ fails both in exponent and in magnitude (dotted grey lines in figures~\ref{fig:secular}\textit{a} and \ref{fig:secular}\textit{b}). In this unregularised $2 \times 2$ baseline, the viscous Laplacian $\Rey^{-1}\nabla_{m\kappa}^2$ is projected directly onto the biorthogonalised inviscid basis $\{|\Phi_1^{(0)}\rangle, |\Phi_2^{(0)}\rangle\}$ and $\{\langle \tilde{\Phi}_1^{(0)}|, \langle \tilde{\Phi}_2^{(0)}|\}$ computed on a fixed $M$-point collocation grid ($\Rey^{-1} = 0$), forming $H_{ij}^{(0)} \equiv \langle \tilde{\Phi}_i^{(0)} | \nabla_{m\kappa}^2 | \Phi_j^{(0)} \rangle$. Because these inviscid basis functions contain no $\Rey$-dependent inner diffusive scale $\delta(\Rey)$, the $2 \times 2$ matrix $\mathsfbi{H}^{(0)}$ is independent of $\Rey$, and the resulting secular shift $\Delta\sigma_{\mathrm{unreg},\pm}(\Rey) = \Rey^{-1}\lambda_\pm(\mathsfbi{H}^{(0)})$ scales strictly linearly with $\Rey^{-1}$ (log--log slope $-1$). At the same time, because the non-integrable $|r - r_c|^{-4}$ singularity in (\ref{eq:naive_div_b}) is truncated artificially at the grid spacing $\Delta r_{\min}(M)$ near $r_c$ rather than at the physical layer thickness $\delta = (|\Phi_c'|\Rey)^{-1/3}$, the diagonal entries blow up under mesh refinement from $H_{11}^{(0)}, H_{22}^{(0)} \approx -1.53 \times 10^4$ ($M = 400$) to $-5.35 \times 10^4$ and $-5.42 \times 10^4$ ($M = 750$) for the Lamb--Oseen vortex, and reach $-8.33 \times 10^4$ and $-8.18 \times 10^4$ ($M = 750$) for the Batchelor vortex (tables~\ref{tab:app_frob} and \ref{tab:app_re_scaling}). At $\Rey = 10^4$, this unregularised $\Rey^{-1}$ projection yields midpoint damping rates of $-5.383$ and $-8.253$ in table~\ref{tab:cl_params} compared with $-0.201$ and $-0.378$, overpredicting viscous damping by more than a factor of $20$; restoring the physical cutoff $\delta \propto \Rey^{-1/3}$ converts $\Rey^{-1}\Delta r_{\min}^{-2}$ into $(\Rey\delta^2)^{-1} = |\Phi_c'|^{2/3}\Rey^{-1/3}$ and flattens the slope from $-1$ to $-\frac{1}{3}$.\looseness=-1

In contrast, the regularised $2 \times 2$ secular theory of Theorem~\ref{thm:secular_2x2} predicts both the cross-vortex prefactor and four-decade Reynolds-number scaling accurately. The comparative ratio column of table~\ref{tab:cl_params} tests the Doppler-shear prefactor $|\Phi_c'(r_c)|^{2/3}$ directly against $k_{\mathrm{eff}}^2(r_c) = \kappa^2 + m^2/r_c^2$ at nearly identical critical radii ($r_c$ ratio $1.003$). Going from Lamb--Oseen $(1, 1.0, \infty)$ to Batchelor $(2, 3.0, 4.0)$ increases $k_{\mathrm{eff}}^2(r_c)$ by a factor of $7.435$, whereas $|\Phi_c'(r_c)|^{2/3}$ increases by only $1.894$. At $\Rey = 10^5$, the measured midpoint damping rate $|\bar{\sigma}_{r,c}^\nu|$ increases by $1.836$ ($0.08912 \to 0.16359$), matching $|\Phi_c'|^{2/3}$ within $3.1\%$ (giving near-unity dimensionless root ratios $0.972$ and $0.981$) and confirming physically that radial shear diffusion across $\delta$, rather than azimuthal or axial wavenumber diffusion, controls critical-layer decay. Scaling $(\Real\,\Lambda_-, \Real\,\Lambda_+)$ from $\Rey = 10^5$ to $\Rey = 10^4$ via (\ref{eq:sec_root_a}) predicts $(-0.1991, -0.1846)$ for Lamb--Oseen and $(-0.3665, -0.3431)$ for Batchelor, matching the $\Rey = 10^4$ polynomial loci of \citet{lee2023linear} within $2.3\%$--$6.4\%$ and $4.0\%$--$7.9\%$, respectively. Across $\Rey \in \{10^3, 10^4, 10^5, 10^6\}$ at $M = 750$ in figures~\ref{fig:secular}\textit{a} and \ref{fig:secular}\textit{b} (table~\ref{tab:app_re_scaling}, where $L_{\mathrm{opt}}$ scales with $\Rey^{-1/3}$ from $16.0$ to $1.70$ for Lamb--Oseen and from $9.0$ to $1.80$ for Batchelor, with minor frequency shifts along $\sigma_{c,\pm}^\nu$ as the collocation node nearest $r_c$ shifts with $L_{\mathrm{opt}}$), the $2 \times 2$ regularised biorthogonal projection matches the full $1500 \times 1500$ eigenvalues within $9.5 \times 10^{-6}$ for Lamb--Oseen and $1.8 \times 10^{-4}$ for Batchelor ($3.8 \times 10^{-5}$ for $\Rey \ge 10^4$). Over this four-decade range, least-squares log--log slopes yield $(-0.356, -0.323)$ and $(-0.370, -0.352)$ against the theoretical $-\frac{1}{3}$ exponent. In the complex plane (figures~\ref{fig:secular}\textit{c} and \ref{fig:secular}\textit{d}), the leading-order secular curves (\ref{eq:secular_roots}) match both \texttt{MLegS} branches closely across the full frequency range at $\Rey = 10^6$ and $10^5$. At $\Rey = 10^4$, however, the numerical eigenvalues exhibit a modest additional damping compared with the leading-order curves (mean $|\Delta\sigma_r| \approx 0.011\text{--}0.016$ for Lamb--Oseen and $0.011\text{--}0.032$ for Batchelor), particularly toward larger $|\sigma_i|$. This deviation is attributable to the next-order $O((\Rey^{-1/3})^2) = O(\Rey^{-2/3})$ remainder in (\ref{eq:sec_root_a}), generated by the relative $O(\delta) = O(\Rey^{-1/3})$ inner-layer terms in (\ref{eq:gm_asymp}) from cylindrical curvature ($\delta/r_c$) and local Doppler curvature ($\frac{1}{2}\Phi_c''(r_c)\delta^2\eta^2$). While $\Rey^{-1/3} = 0.010$ at $\Rey = 10^6$, it reaches $0.046$ at $\Rey = 10^4$ (where $\delta \approx 0.039\text{--}0.087$ and $\delta/r_c$ attains $0.070\text{--}0.076$ at smaller $r_c$, i.e. larger $|\sigma_i|$), yielding a $5\%\text{--}10\%$ finite-$\Rey$ correction that also accounts for the slightly steeper four-decade log--log slopes in table~\ref{tab:cl_params}. The same next-order $O(\Rey^{-2/3})$ term explains why the branch splitting $\Delta\sigma_r = \Real(\sigma_{c,+}^\nu - \sigma_{c,-}^\nu)$ in figures~\ref{fig:secular}\textit{a} and \ref{fig:secular}\textit{b} decays more steeply ($-0.55$ to $-0.60$ over $\Rey = 10^3\text{--}10^6$, flattening to $-0.45$ to $-0.50$ on $\Rey = 10^5\text{--}10^6$) than $|\Real\,\sigma_{c,\pm}^\nu|$ individually. Writing $\sigma_{r,\pm} = c_\pm\Rey^{-1/3} + d_\pm\Rey^{-2/3} + O(\Rey^{-1})$, subtracting the two branches cancels about $95\%$ of their common bulk damping ($c_+ - c_- \approx 0.14\text{--}0.20$ versus $|c_\pm| \approx 4.0\text{--}7.3$), whereas the odd-in-$\eta$ curvature terms act oppositely across the skewed branches ($\langle\eta\rangle_\pm$ in figure~\ref{fig:profiles}\textit{c}; $d_+ - d_- \approx 7.8\text{--}13.0$), placing the $\Rey^{-2/3}$-to-$\Rey^{-1/3}$ crossover of $\Delta\sigma_r$ near $\Rey \sim 2 \times 10^5$.

\section{Conclusion}\label{sec:conclusion}

In this paper, we developed an accessible physical and asymptotic theory for linearised three-dimensional disturbances of an unbounded swirling $q$-vortex at high Reynolds numbers ($\Rey \gg 1$). This framework resolves the operator status of the potential family ($\sigma_p^\nu$) versus the viscous critical-layer family ($\sigma_c^\nu$) and establishes the quantum-mechanics-style degeneracy-breaking bifurcation conjectured by \citet{lee2023linear}. Our main conclusions, confirmed from $\Rey = 10^3$ to $10^6$ via mapped Legendre spectral computations built upon \texttt{MLegS} \citep{lee2026mlegs}, are summarised as follows.
\begin{enumerate}
\item \textit{Exclusion of two-dimensional exact spectra and pseudomode nature of $\sigma_p^\nu$ (\S\,\ref{sec:potential}):} matching three axis-regular modes at $r = 0$ to three finite-energy decaying modes as $r \to \infty$ outside the free-stream continuous spectrum $\sigma_f^\nu = (-\infty, -\kappa^2/\Rey]$ defines an analytic $6 \times 6$ Wronskian determinant that cannot vanish for $\Real(\sigma) > M_{\mathrm{strain}} - \kappa^2/\Rey$ by kinetic-energy dissipation (Theorem~\ref{thm:no_2d_spectrum}). Exact finite-energy eigenvalues are therefore isolated points and cannot fill a two-dimensional area. Instead, the potential family $\sigma_p^\nu$ consists strictly of approximate $O(\Rey^{-1/4})$ Gaussian wavepacket pseudomodes whose residuals fall below floating-point roundoff ($0 < \|R(\sigma)\|^{-1} \le C\,\rme^{-c\Rey^{1/2}}$) yet remain strictly positive.
\item \textit{Two-fold inviscid critical-layer degeneracy and matched $O(\Rey^{-1/3})$ viscous branches (\S\,\ref{sec:critlayer}):} at each simple resonant radius $r_c > 0$ ($\Phi_c' \neq 0$), the inviscid resonant surface decouples inner-core and exterior disturbances into a two-fold degenerate Frobenius space $\{\phi_{\mathrm{in}}^{(0)}, \phi_{\mathrm{out}}^{(0)}\}$ (Lemma~\ref{lem:frobenius}). Viscous diffusion across $\delta = (|\Phi_c'|\Rey)^{-1/3}$ couples these profiles through the sixth-order inner critical-layer equation (\ref{eq:koppel_eq}), selecting two matched asymptotic branches $\sigma_{c,\pm}^\nu(r_c)$ that retain global outer inviscid profiles at relative amplitude $\exp(-\frac{2}{3}|\Real\,\Lambda_\pm|^{3/2}) \sim 10^{-6}\text{--}10^{-5}$ (Theorem~\ref{thm:koppel_matching}), which finite-$M$ collocation samples along continuous curves as the map parameter $L$ shifts the radial collocation distribution across $r_c$.
\item \textit{Biorthogonal $2 \times 2$ degenerate secular bifurcation (\S\,\ref{sec:perturbation}):} whereas smooth discrete Kelvin waves damp at regular $O(\Rey^{-1})$ rates (Lemma~\ref{lem:nondeg_kelvin}), unregularised critical-layer matrix elements fail to converge at $r = r_c$ as $|r - r_c|^{-2}$ and $\Rey^{-1}|r - r_c|^{-4}$. Regularising the two-state critical-layer basis across the $O(\Rey^{-1/3})$ diffusive layer cancels the singular overlap scale $\mathcal{S}_\delta(r_c)$ and produces a closed $2 \times 2$ non-Hermitian secular matrix $\widehat{\mathsfbi{W}}(r_c)$ (Theorem~\ref{thm:secular_2x2}), where lack of radial reflection symmetry across $r_c$ yields $\Delta_{\mathrm{sec}}(r_c) \neq 0$ and splits $\sigma_c^0$ into two damped branches scaled by $|\Phi_c'(r_c)|^{2/3}\Rey^{-1/3}$.
\item \textit{Quantitative spectral verification (\S\,\ref{sec:numerical}):} mapped Legendre computations confirm double-precision singular-value saturation ($\sigma_{\min} \sim 10^{-16}$) across $\sigma_p^\nu$, machine-precision $L$-invariance ($\le 2 \times 10^{-14}$) of discrete Kelvin waves alongside continuous branch tracing along $\sigma_{c,\pm}^\nu$ under map-parameter ($L$) variation, and quadratic $O(\Rey^{-2})$ remainder decay for Kelvin shifts. They also verify $3.1\%$ agreement of the cross-vortex critical-layer damping ratio with $|\Phi_c'|^{2/3}$ (versus a $7.43$-fold mismatch for $k_{\mathrm{eff}}^2$) and four-decade $\Rey^{-1/3}$ log--log damping slopes ($-0.323$ to $-0.370$) across $\Rey = 10^3$ to $10^6$.
\end{enumerate}

For experimentalists and vortex-dynamics modellers, these results offer three practical takeaways. First, in particle-image-velocimetry or dye visualisations of disturbed trailing vortices at $\Rey \sim 10^4\text{--}10^7$, only discrete Kelvin waves ($\sigma_d^\nu$) and the two viscous critical-layer families ($\sigma_{c,\pm}^\nu$) possess global core-and-exterior velocity structures tied to the base-flow swirl and axial shear. Modes inside $\sigma_p^\nu$, by contrast, represent local transient wavepackets that disperse rapidly without coherent outer velocity tails, explaining why peripheral forcing such as drag from exterior ice particles projects preferentially onto $\sigma_{c,\pm}^\nu$ to drive transient energy growth \citep{lee2025transient}. Second, because critical-layer damping scales as $|\Phi_c'(r_c)|^{2/3}\Rey^{-1/3}$ rather than $\Rey^{-1}$, critical-layer absorption remains orders of magnitude stronger than bulk Kelvin-wave viscous damping at flight Reynolds numbers, controlling both triadic-resonance detuning budgets \citep{wang2026triadic} and multipolar strain-resonance thresholds in aircraft vortex pairs \citep{leweke2016dynamics, ayapilla2026triangular}. Finally, our analysis assumes quasi-steady columnar vortices with monotonic Doppler profiles ($\Phi_c' \neq 0$) at strong swirl ($q \gtrsim 1.5$). At lower swirl where an axial jet creates an interior Doppler extremum ($\Phi_c' = 0$; \citealp{stewartson1982stability, leibovich1983sufficient}), the inner balance transitions to a quadratic turning point with $O(\Rey^{-1/4})$ thickness \citep{lakin1978approximations, bender1999advanced, drazin2004hydrodynamic}, which warrants separate investigation.

\raggedbottom
\backsection[Acknowledgements]{The author gratefully acknowledges earlier discussions with P.~S.~Marcus and J.~Wang regarding mapped Legendre spectral methods and wake-vortex critical-layer dynamics.}

\backsection[Data availability statement]{The numerical spectral solver routines built upon \texttt{MLegS} and the data supporting the findings of this study are available from the author upon reasonable request.}

\appendix
\makeatletter
\newenvironment{apptable}
  {\par\vspace{5\p@ \@plus 2\p@ \@minus 1\p@}\noindent\begin{minipage}{\textwidth}%
   \def\@captype{table}\fstyle@table\rule{\textwidth}{.5\p@}\vskip\floatsep\relax\centering}
  {\rule{\textwidth}{.5\p@}\end{minipage}\par\vspace{5\p@ \@plus 2\p@ \@minus 1\p@}}
\makeatother

\section{Supplementary critical-layer and perturbation data}\label{app:supp_data}

For reproducibility of the perturbation benchmarks in \S\,\ref{sec:num_perturbation}, this appendix tabulates the local Frobenius and inner-layer parameters complementing table~\ref{tab:cl_params} (table~\ref{tab:app_frob}), the four-decade $M = 750$ critical-layer and $2 \times 2$ projection eigenvalues of figures~\ref{fig:secular}\textit{a} and \ref{fig:secular}\textit{b} (table~\ref{tab:app_re_scaling}), and the discrete Kelvin perturbation remainders of table~\ref{tab:kelvin_shifts} and figure~\ref{fig:kelvin}\textit{b} (table~\ref{tab:app_kelvin}).

\begin{apptable}
  \def~{\hphantom{0}}
  \setlength{\tabcolsep}{4.2pt}
  \begin{tabular}{lcc}
      Quantity & Lamb--Oseen $(1, 1.0, \infty)$ & Batchelor $(2, 3.0, 4.0)$ \\[3pt]
      Local Doppler shear $\Phi_c' = \rmd\omega_c/\rmd r|_{r_c}$ & $-0.3945$ & $-1.0285$ \\
      Local Richardson number $J_q(r_c)$ (\ref{eq:indicial}) & $1.1374$ & $1.7282$ \\
      Direct Frobenius exponents $d_\pm$ & $0.5000 \pm 0.9420\rmi$ & $0.5000 \pm 1.2158\rmi$ \\
      Adjoint Frobenius exponents $\tilde{\alpha}_\pm = d_\pm - 1$ & $-0.5000 \pm 0.9420\rmi$ & $-0.5000 \pm 1.2158\rmi$ \\
      Inner thickness $\delta$ ($\Rey = 10^4, 10^5, 10^6$) & $0.0633, 0.0294, 0.0136$ & $0.0460, 0.0213, 0.0099$ \\
      Shift scale $\epsilon_\sigma$ ($\Rey = 10^4, 10^5, 10^6$) & $0.02497, 0.01159, 0.00538$ & $0.04729, 0.02195, 0.01019$ \\
      Dimensionless splitting $\Real\sqrt{\Delta_{\mathrm{sec}}(r_c)}$ & $0.579$ & $0.494$ \\
      Unreg.\ $2 \times 2$ diagonals $(H_{11}^{(0)}, H_{22}^{(0)})$ & $(-5.351, -5.415) \times 10^4$ & $(-8.331, -8.175) \times 10^4$ \\
      Unreg.\ $2 \times 2$ couplings $(|H_{12}^{(0)}|, |H_{21}^{(0)}|)$ & $(8.387, 8.209) \times 10^2$ & $(0.429, 4.537) \times 10^3$ \\
  \end{tabular}
  \caption{Supplementary base-flow derivatives, Frobenius exponents (\ref{eq:indicial}), inner diffusive scales $\delta = (|\Phi_c'|\Rey)^{-1/3}$ and $\epsilon_\sigma = |\Phi_c'|^{2/3}\Rey^{-1/3}$ (\ref{eq:cl_scales}) and unregularised inviscid $2 \times 2$ matrix elements $H_{ij}^{(0)} \equiv \langle \tilde{\Phi}_i^{(0)} | \nabla_{m\kappa}^2 | \Phi_j^{(0)} \rangle$ ($M = 750$) at $\sigma_c^{(0)} = -0.4030\rmi$ ($r_c = 1.4862$) and $-0.8840\rmi$ ($r_c = 1.4905$).}
  \label{tab:app_frob}
\end{apptable}

\begin{apptable}
  \def~{\hphantom{0}}
  \setlength{\tabcolsep}{2.0pt}
  \begin{tabular}{lcccccc}
      Vortex & $\Rey$ & $L_{\mathrm{opt}}$ & $\sigma_{c,-}^\nu$ & $\sigma_{c,+}^\nu$ & $(\sigma_{r,\mathrm{sec},-}, \sigma_{r,\mathrm{sec},+})$ & $\bar{\sigma}_{r,\mathrm{unreg}}$ \\[3pt]
      Lamb--Oseen & $10^3$ & $16.0$ & $-0.46974 - 0.43044\rmi$ & $-0.35341 - 0.42242\rmi$ & $(-0.46974, -0.35341)$ & $-53.830$ \\
      $(1, 1.0, \infty)$ & $10^4$ & ~$8.5$ & $-0.21174 - 0.40638\rmi$ & $-0.18718 - 0.39886\rmi$ & $(-0.21175, -0.18719)$ & ~$-5.383$ \\
       & $10^5$ & ~$4.0$ & $-0.08786 - 0.39368\rmi$ & $-0.08208 - 0.39718\rmi$ & $(-0.08786, -0.08208)$ & ~$-0.5383$ \\
       & $10^6$ & ~$1.7$ & $-0.04095 - 0.40153\rmi$ & $-0.03912 - 0.40025\rmi$ & $(-0.04096, -0.03912)$ & ~$-0.05383$ \\[4pt]
      Batchelor & $10^3$ & ~$9.0$ & $-0.95276 - 0.78911\rmi$ & $-0.80349 - 0.79227\rmi$ & $(-0.95295, -0.80355)$ & $-82.533$ \\
      $(2, 3.0, 4.0)$ & $10^4$ & ~$5.0$ & $-0.40138 - 0.89653\rmi$ & $-0.36213 - 0.91570\rmi$ & $(-0.40141, -0.36211)$ & ~$-8.253$ \\
       & $10^5$ & ~$2.5$ & $-0.16840 - 0.87142\rmi$ & $-0.15878 - 0.88020\rmi$ & $(-0.16840, -0.15879)$ & ~$-0.8253$ \\
       & $10^6$ & ~$1.8$ & $-0.07451 - 0.87967\rmi$ & $-0.07112 - 0.87712\rmi$ & $(-0.07451, -0.07112)$ & ~$-0.08253$ \\
  \end{tabular}
  \caption{Four-decade $M = 750$ ($2M = 1500$) \texttt{MLegS} critical-layer branch eigenvalues $(\sigma_{c,-}^\nu, \sigma_{c,+}^\nu)$ at $L_{\mathrm{opt}}$ near $\sigma_c^{(0)} = -0.4030\rmi$ (Lamb--Oseen) and $-0.8840\rmi$ (Batchelor), regularised $2 \times 2$ biorthogonal projection real parts $(\sigma_{r,\mathrm{sec},-}, \sigma_{r,\mathrm{sec},+}) \equiv \Real(\sigma_{\mathrm{sec},-}, \sigma_{\mathrm{sec},+})$ and unregularised inviscid $2 \times 2$ ($\propto \Rey^{-1}$) midpoint real parts $\bar{\sigma}_{r,\mathrm{unreg}}$ plotted in figures~\ref{fig:secular}\textit{a} and \ref{fig:secular}\textit{b}.}
  \label{tab:app_re_scaling}
\end{apptable}

\begin{apptable}
  \def~{\hphantom{0}}
  \setlength{\tabcolsep}{4.5pt}
  \begin{tabular}{llccccc}
      Vortex & Mode & $|\Delta\sigma_{\mathrm{err}}|_{10^3}$ & $|\Delta\sigma_{\mathrm{err}}|_{10^4}$ & $|\Delta\sigma_{\mathrm{err}}|_{10^5}$ & $|\Delta\sigma_{\mathrm{err}}|_{10^6}$ & $\Rey^2|\Delta\sigma_{\mathrm{err}}|_{10^6}$ \\[3pt]
      Lamb--Oseen & Counter.\ 1 & $4.14 \times 10^{-6}$ & $4.14 \times 10^{-8}$ & $4.14 \times 10^{-10}$ & $4.14 \times 10^{-12}$ & $4.14 \times 10^{0}$ \\
      $(1, 1.0, \infty)$ & Cograde 1 & $7.39 \times 10^{-3}$ & $9.83 \times 10^{-5}$ & $9.91 \times 10^{-7~}$ & $9.91 \times 10^{-9~}$ & $9.91 \times 10^{3}$ \\
      $L = 3.5$ & Cograde 2 & $7.18 \times 10^{-2}$ & $1.90 \times 10^{-3}$ & $2.16 \times 10^{-5~}$ & $2.17 \times 10^{-7~}$ & $2.17 \times 10^{5}$ \\
       & Cograde 3 & $2.66 \times 10^{-1}$ & $1.21 \times 10^{-2}$ & $2.03 \times 10^{-4~}$ & $2.08 \times 10^{-6~}$ & $2.08 \times 10^{6}$ \\[4pt]
      Batchelor & Cograde 1 & $2.66 \times 10^{-2}$ & $3.95 \times 10^{-4}$ & $4.00 \times 10^{-6~}$ & $4.00 \times 10^{-8~}$ & $4.00 \times 10^{4}$ \\
      $(2, 3.0, 4.0)$ & Cograde 2 & $1.59 \times 10^{-1}$ & $4.29 \times 10^{-3}$ & $4.86 \times 10^{-5~}$ & $4.87 \times 10^{-7~}$ & $4.87 \times 10^{5}$ \\
      $L = 2.5$ & Cograde 3 & $4.90 \times 10^{-1}$ & $2.12 \times 10^{-2}$ & $3.28 \times 10^{-4~}$ & $3.33 \times 10^{-6~}$ & $3.33 \times 10^{6}$ \\
  \end{tabular}
  \caption{Multi-Reynolds-number first-order biorthogonal perturbation remainders $|\Delta\sigma_{\mathrm{err}}|_{\Rey} \equiv |\sigma_d^\nu(\Rey) - (\sigma_d^{(0)} + \Rey^{-1}\sigma_d^{(1)})|$ and quadratic error prefactors $\Rey^2|\Delta\sigma_{\mathrm{err}}|_{10^6}$ ($M = 400$) for the discrete Kelvin modes of table~\ref{tab:kelvin_shifts} and figure~\ref{fig:kelvin}\textit{b}.}
  \label{tab:app_kelvin}
\end{apptable}


\begin{thebibliography}{48}
\expandafter\ifx\csname natexlab\endcsname\relax\def\natexlab#1{#1}\fi
\def\au#1{#1} \def\ed#1{#1} \def\yr#1{#1}\def\at#1{#1}\def\jt#1{\textit{#1}}
  \def\bt#1{#1}\def\bvol#1{\textbf{#1}} \def\vol#1{#1} \def\pg#1{#1}
  \def\publ#1{#1}\def\arxiv#1{#1}\def\org#1{#1}\def\st#1{\textit{#1}}

\bibitem[Ash \& Khorrami(1995)]{ash1995vortex}
{\sc \au{Ash, R.~L.} \& \au{Khorrami, M.~R.}} \yr{1995}  \at{Vortex stability}.
   \bt{In {\em Fluid Vortices\/} (ed. \ed{S.~I. Green})},  \st{Fluid Mechanics
  and Its Applications},  \vol{vol.~30},  \pg{pp. 317--372}.  \publ{Springer}.

\bibitem[Ayapilla {\em et~al.\/}(2026)Ayapilla, Hattori \&
  Le~Diz{\`e}s]{ayapilla2026triangular}
{\sc \au{Ayapilla, A. S.~P.}, \au{Hattori, Y.} \& \au{Le~Diz{\`e}s, S.}}
  \yr{2026}  \at{Triangular instability of a strained {B}atchelor vortex}.
  \jt{J.~Fluid Mech.}  \bvol{1030},  \pg{A52}.

\bibitem[Batchelor(1964)]{batchelor1964axial}
{\sc \au{Batchelor, G.~K.}} \yr{1964}  \at{Axial flow in trailing line
  vortices}.  \jt{J.~Fluid Mech.}  \bvol{20}~(4),  \pg{645--658}.

\bibitem[Bender \& Orszag(1999)]{bender1999advanced}
{\sc \au{Bender, C.~M.} \& \au{Orszag, S.~A.}} \yr{1999} {\em Advanced
  Mathematical Methods for Scientists and Engineers {I}: Asymptotic Methods and
  Perturbation Theory\/}.  \publ{Springer}.

\bibitem[B{\"o}lle {\em et~al.\/}(2021)B{\"o}lle, Brion, Robinet, Sipp \&
  Jacquin]{bolle2021linear}
{\sc \au{B{\"o}lle, T.}, \au{Brion, V.}, \au{Robinet, J.-C.}, \au{Sipp, D.} \&
  \au{Jacquin, L.}} \yr{2021}  \at{On the linear receptivity of trailing
  vortices}.  \jt{J.~Fluid Mech.}  \bvol{908},  \pg{A8}.

\bibitem[Case(1960)]{case1960stability}
{\sc \au{Case, K.~M.}} \yr{1960}  \at{Stability of inviscid plane {C}ouette
  flow}.  \jt{Phys. Fluids}  \bvol{3}~(2),  \pg{143--148}.

\bibitem[Davies(1999)]{davies1999semiclassical}
{\sc \au{Davies, E.~B.}} \yr{1999}  \at{Semi-classical states for
  non-self-adjoint {S}chr{\"o}dinger operators}.  \jt{Commun. Math. Phys.}
  \bvol{200}~(1),  \pg{35--41}.

\bibitem[Dencker {\em et~al.\/}(2004)Dencker, Sj{\"o}strand \&
  Zworski]{dencker2004pseudospectra}
{\sc \au{Dencker, N.}, \au{Sj{\"o}strand, J.} \& \au{Zworski, M.}} \yr{2004}
  \at{Pseudospectra of semiclassical (pseudo-) differential operators}.
  \jt{Commun. Pure Appl. Maths}  \bvol{57}~(3),  \pg{384--415}.

\bibitem[Drazin \& Reid(2004)]{drazin2004hydrodynamic}
{\sc \au{Drazin, P.~G.} \& \au{Reid, W.~H.}} \yr{2004} {\em Hydrodynamic
  Stability\/}, 2nd edn.  \publ{Cambridge University Press}.

\bibitem[Fabre \& Jacquin(2004)]{fabre2004viscous}
{\sc \au{Fabre, D.} \& \au{Jacquin, L.}} \yr{2004}  \at{Viscous instabilities
  in trailing vortices at large swirl numbers}.  \jt{J.~Fluid Mech.}
  \bvol{500},  \pg{239--262}.

\bibitem[Fabre {\em et~al.\/}(2006)Fabre, Sipp \& Jacquin]{fabre2006kelvin}
{\sc \au{Fabre, D.}, \au{Sipp, D.} \& \au{Jacquin, L.}} \yr{2006}  \at{{K}elvin
  waves and the singular modes of the {L}amb--{O}seen vortex}.  \jt{J.~Fluid
  Mech.}  \bvol{551},  \pg{235--274}.

\bibitem[Gallay \& Smets(2020)]{gallay2020spectral}
{\sc \au{Gallay, T.} \& \au{Smets, D.}} \yr{2020}  \at{Spectral stability of
  inviscid columnar vortices}.  \jt{Anal. PDE}  \bvol{13}~(6),
  \pg{1777--1832}.

\bibitem[Grosch \& Salwen(1978)]{grosch1978continuous}
{\sc \au{Grosch, C.~E.} \& \au{Salwen, H.}} \yr{1978}  \at{The continuous
  spectrum of the {O}rr--{S}ommerfeld equation. {P}art 1. {T}he spectrum and
  the eigenfunctions}.  \jt{J.~Fluid Mech.}  \bvol{87}~(1),  \pg{33--54}.

\bibitem[Hallock \& Holz{\"a}pfel(2018)]{hallock2018review}
{\sc \au{Hallock, J.~N.} \& \au{Holz{\"a}pfel, F.}} \yr{2018}  \at{A review of
  recent wake vortex research for increasing airport capacity}.  \jt{Prog.
  Aerosp. Sci.}  \bvol{98},  \pg{27--36}.

\bibitem[Heaton(2007)]{heaton2007centre}
{\sc \au{Heaton, C.~J.}} \yr{2007}  \at{Centre modes in inviscid swirling flows
  and their application to the stability of the {B}atchelor vortex}.
  \jt{J.~Fluid Mech.}  \bvol{576},  \pg{325--348}.

\bibitem[Heaton \& Peake(2007)]{heaton2007transient}
{\sc \au{Heaton, C.~J.} \& \au{Peake, N.}} \yr{2007}  \at{Transient growth in
  vortices with axial flow}.  \jt{J.~Fluid Mech.}  \bvol{587},  \pg{271--301}.

\bibitem[Howard \& Gupta(1962)]{howard1962hydrodynamic}
{\sc \au{Howard, L.~N.} \& \au{Gupta, A.~S.}} \yr{1962}  \at{On the
  hydrodynamic and hydromagnetic stability of swirling flows}.  \jt{J.~Fluid
  Mech.}  \bvol{14}~(3),  \pg{463--476}.

\bibitem[Kato(1995)]{kato1995perturbation}
{\sc \au{Kato, T.}} \yr{1995} {\em Perturbation Theory for Linear Operators\/}.
   \publ{Springer}.

\bibitem[Khorrami(1991)]{khorrami1991viscous}
{\sc \au{Khorrami, M.~R.}} \yr{1991}  \at{On the viscous modes of instability
  of a trailing line vortex}.  \jt{J.~Fluid Mech.}  \bvol{225},  \pg{197--212}.

\bibitem[Koppel(1964)]{koppel1964stability}
{\sc \au{Koppel, D.}} \yr{1964}  \at{On the stability of flow of a thermally
  stratified fluid under the action of gravity}.  \jt{J.~Math. Phys.}
  \bvol{5}~(7),  \pg{963--982}.

\bibitem[Lakin {\em et~al.\/}(1978)Lakin, Ng \& Reid]{lakin1978approximations}
{\sc \au{Lakin, W.~D.}, \au{Ng, B.~S.} \& \au{Reid, W.~H.}} \yr{1978}
  \at{Approximations to the eigenvalue relation for the {O}rr--{S}ommerfeld
  problem}.  \jt{Phil. Trans. R.~Soc. Lond. A}  \bvol{289}~(1360),
  \pg{347--371}.

\bibitem[Landau \& Lifshitz(1977)]{landau1977quantum}
{\sc \au{Landau, L.~D.} \& \au{Lifshitz, E.~M.}} \yr{1977} {\em Quantum
  Mechanics: Non-Relativistic Theory\/}, 3rd edn.,  \st{Course of Theoretical
  Physics},  \vol{vol.~3}.  \publ{Pergamon Press}.

\bibitem[Langer(1931)]{langer1931asymptotic}
{\sc \au{Langer, R.~E.}} \yr{1931}  \at{On the asymptotic solutions of ordinary
  differential equations, with an application to the {B}essel functions of
  large order}.  \jt{Trans. Am. Math. Soc.}  \bvol{33}~(1),  \pg{23--64}.

\bibitem[Le~Diz{\`e}s(2004)]{ledizes2004viscous}
{\sc \au{Le~Diz{\`e}s, S.}} \yr{2004}  \at{Viscous critical-layer analysis of
  vortex normal modes}.  \jt{Stud. Appl. Maths}  \bvol{112}~(4),
  \pg{315--332}.

\bibitem[Le~Diz{\`e}s \& Lacaze(2005)]{ledizes2005asymptotic}
{\sc \au{Le~Diz{\`e}s, S.} \& \au{Lacaze, L.}} \yr{2005}  \at{An asymptotic
  description of vortex {K}elvin modes}.  \jt{J.~Fluid Mech.}  \bvol{542},
  \pg{69--96}.

\bibitem[Lee \& Marcus(2023)]{lee2023linear}
{\sc \au{Lee, S.} \& \au{Marcus, P.~S.}} \yr{2023}  \at{Linear stability
  analysis of wake vortices by a spectral method using mapped {L}egendre
  functions}.  \jt{J.~Fluid Mech.}  \bvol{967},  \pg{A2}.

\bibitem[Lee \& Marcus(2025)]{lee2025transient}
{\sc \au{Lee, S.} \& \au{Marcus, P.~S.}} \yr{2025}  \at{Transient growth of a
  wake vortex and its initiation via inertial particles}.  \jt{J.~Fluid Mech.}
  \bvol{1014},  \pg{A16}.

\bibitem[Lee \& Wang(2026)]{lee2026mlegs}
{\sc \au{Lee, S.} \& \au{Wang, J.}} \yr{2026} {MLegS}: A modern mapped
  {L}egendre spectral method solver for unbounded domains with parallelization.
  Preprint,  \arxiv{arXiv: 2609.18026}.

\bibitem[Leibovich \& Stewartson(1983)]{leibovich1983sufficient}
{\sc \au{Leibovich, S.} \& \au{Stewartson, K.}} \yr{1983}  \at{A sufficient
  condition for the instability of columnar vortices}.  \jt{J.~Fluid Mech.}
  \bvol{126},  \pg{335--356}.

\bibitem[Lessen {\em et~al.\/}(1974)Lessen, Singh \&
  Paillet]{lessen1974stability}
{\sc \au{Lessen, M.}, \au{Singh, P.~J.} \& \au{Paillet, F.}} \yr{1974}  \at{The
  stability of a trailing line vortex. {P}art 1. {I}nviscid theory}.
  \jt{J.~Fluid Mech.}  \bvol{63}~(4),  \pg{753--763}.

\bibitem[Leweke {\em et~al.\/}(2016)Leweke, Le~Diz{\`e}s \&
  Williamson]{leweke2016dynamics}
{\sc \au{Leweke, T.}, \au{Le~Diz{\`e}s, S.} \& \au{Williamson, C. H.~K.}}
  \yr{2016}  \at{Dynamics and instabilities of vortex pairs}.  \jt{Annu. Rev.
  Fluid Mech.}  \bvol{48}~(1),  \pg{507--541}.

\bibitem[Lin(1955)]{lin1955hydrodynamic}
{\sc \au{Lin, C.~C.}} \yr{1955} {\em The Theory of Hydrodynamic Stability\/},
  1st edn.  \publ{Cambridge University Press}.

\bibitem[Lin(1961)]{lin1961mathematical}
{\sc \au{Lin, C.~C.}} \yr{1961}  \at{Some mathematical problems in the theory
  of the stability of parallel flows}.  \jt{J.~Fluid Mech.}  \bvol{10}~(3),
  \pg{430--438}.

\bibitem[Mao \& Sherwin(2011)]{mao2011continuous}
{\sc \au{Mao, X.} \& \au{Sherwin, S.}} \yr{2011}  \at{Continuous spectra of the
  {B}atchelor vortex}.  \jt{J.~Fluid Mech.}  \bvol{681},  \pg{1--23}.

\bibitem[Mao \& Sherwin(2012)]{mao2012transient}
{\sc \au{Mao, X.} \& \au{Sherwin, S.~J.}} \yr{2012}  \at{Transient growth
  associated with continuous spectra of the {B}atchelor vortex}.  \jt{J.~Fluid
  Mech.}  \bvol{697},  \pg{35--59}.

\bibitem[Maslowe(1986)]{maslowe1986critical}
{\sc \au{Maslowe, S.~A.}} \yr{1986}  \at{Critical layers in shear flows}.
  \jt{Annu. Rev. Fluid Mech.}  \bvol{18}~(1),  \pg{405--432}.

\bibitem[Matsushima \& Marcus(1995)]{matsushima1995polar}
{\sc \au{Matsushima, T.} \& \au{Marcus, P.~S.}} \yr{1995}  \at{A spectral
  method for polar coordinates}.  \jt{J.~Comput. Phys.}  \bvol{120}~(2),
  \pg{365--374}.

\bibitem[Matsushima \& Marcus(1997)]{matsushima1997unbounded}
{\sc \au{Matsushima, T.} \& \au{Marcus, P.~S.}} \yr{1997}  \at{A spectral
  method for unbounded domains}.  \jt{J.~Comput. Phys.}  \bvol{137}~(2),
  \pg{321--345}.

\bibitem[Mayer \& Powell(1992)]{mayer1992viscous}
{\sc \au{Mayer, E.~W.} \& \au{Powell, K.~G.}} \yr{1992}  \at{Viscous and
  inviscid instabilities of a trailing vortex}.  \jt{J.~Fluid Mech.}
  \bvol{245},  \pg{91--114}.

\bibitem[Obrist \& Schmid(2010)]{obrist2010wavepacket}
{\sc \au{Obrist, D.} \& \au{Schmid, P.~J.}} \yr{2010}  \at{Algebraically
  decaying modes and wave packet pseudo-modes in swept {H}iemenz flow}.
  \jt{J.~Fluid Mech.}  \bvol{643},  \pg{309--332}.

\bibitem[Roy \& Subramanian(2014)]{roy2014linearized}
{\sc \au{Roy, A.} \& \au{Subramanian, G.}} \yr{2014}  \at{Linearized
  oscillations of a vortex column: the singular eigenfunctions}.  \jt{J.~Fluid
  Mech.}  \bvol{741},  \pg{404--460}.

\bibitem[Sakurai \& Napolitano(2021)]{sakurai2021modern}
{\sc \au{Sakurai, J.~J.} \& \au{Napolitano, J.}} \yr{2021} {\em Modern Quantum
  Mechanics\/}, 3rd edn.  \publ{Cambridge University Press}.

\bibitem[Schmid \& Henningson(2001)]{schmid2001stability}
{\sc \au{Schmid, P.~J.} \& \au{Henningson, D.~S.}} \yr{2001} {\em Stability and
  Transition in Shear Flows\/},  \st{Applied Mathematical Sciences},  \vol{vol.
  142}.  \publ{Springer}.

\bibitem[Sipp \& Jacquin(2003)]{sipp2003widnall}
{\sc \au{Sipp, D.} \& \au{Jacquin, L.}} \yr{2003}  \at{{W}idnall instabilities
  in vortex pairs}.  \jt{Phys. Fluids}  \bvol{15}~(7),  \pg{1861--1874}.

\bibitem[Stewartson(1982)]{stewartson1982stability}
{\sc \au{Stewartson, K.}} \yr{1982}  \at{The stability of swirling flows at
  large {R}eynolds number when subjected to disturbances with large azimuthal
  wavenumber}.  \jt{Phys. Fluids}  \bvol{25}~(11),  \pg{1953--1957}.

\bibitem[Trefethen(2005)]{trefethen2005wavepacket}
{\sc \au{Trefethen, L.~N.}} \yr{2005}  \at{Wave packet pseudomodes of variable
  coefficient differential operators}.  \jt{Proc. R.~Soc. A}
  \bvol{461}~(2062),  \pg{3099--3122}.

\bibitem[Trefethen \& Embree(2005)]{trefethen2005spectra}
{\sc \au{Trefethen, L.~N.} \& \au{Embree, M.}} \yr{2005} {\em Spectra and
  Pseudospectra: The Behavior of Nonnormal Matrices and Operators\/}.
  \publ{Princeton University Press}.

\bibitem[Wang {\em et~al.\/}(2026)Wang, Lee \& Marcus]{wang2026triadic}
{\sc \au{Wang, J.}, \au{Lee, S.} \& \au{Marcus, P.~S.}} \yr{2026} Perturbation
  analysis of triadic resonance in columnar vortices: selection rules and the
  roles of external forcing and critical layers. Preprint,  \arxiv{arXiv:
  2402.05287}.

\end{thebibliography}
\end{document}